\documentclass[
  superscriptaddress,
  reprint,
  amsmath,amssymb,
  aps, physrev,
]{revtex4-2}

\usepackage{graphicx}
\usepackage[T1]{fontenc}
\usepackage{microtype}
\usepackage{dcolumn}
\usepackage{bm}

\usepackage{lipsum}
\usepackage{placeins}
\usepackage{booktabs}

\usepackage[dvipsnames]{xcolor}
\usepackage{soul}

\usepackage[]{markdown}
\usepackage{svg}
\usepackage{pdfpages}

\usepackage{hyperref}
\hypersetup{
  colorlinks=true,
  citecolor=blue,
  linkcolor=blue,
  filecolor=blue,
  urlcolor=blue,
  pdfstartview=FitH,
  pdfpagemode=UseNone
}

\usepackage{cleveref}
\usepackage{nameauth}

\newcommand{\orcid}[1]{\href{https://orcid.org/#1}{\includegraphics[width=8pt]{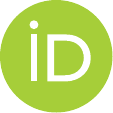}}}

\makeatletter
\AtBeginDocument{\let\LS@rot\@undefined}
\makeatother

\begin{document}

\title{
Spectra-Expert: A Literature-Derived Structured FTIR Knowledge Base for Materials Science Built with Large Language Models
}

\author{Luiz Eduardo F. C. Lopes\orcid{0009-0009-4646-1244}}
\thanks{These authors contributed equally to this work.}
\affiliation{Brazilian Nanotechnology National Laboratory, Brazilian Center for Research in Energy and Materials (LNNano/CNPEM), 13083-100, Campinas, SP, Brazil}

\author{Giovanni Micaroni \orcid{0009-0003-3071-0548}}
\thanks{These authors contributed equally to this work.}
\affiliation{IBM Research Brazil, 04007-900, São Paulo, SP, Brazil}

\author{Pedro Henrique Machado Zanineli\orcid{0009-0008-2359-5218}}
\affiliation{Brazilian Nanotechnology National Laboratory, Brazilian Center for Research in Energy and Materials (LNNano/CNPEM), 13083-100, Campinas, SP, Brazil}
\affiliation{Universidade Federal do ABC (UFABC), 09210-580, Santo André, São Paulo, Brazil}

\author{Marcelo Archanjo \orcid{0000-0001-7153-0402}}
\affiliation{IBM Research Brazil, 04007-900, São Paulo, SP, Brazil}

\author{Bruno Focassio \orcid{0000-0003-4811-7729}}
\email[]{bruno.focassio@lnnano.cnpem.br}
\affiliation{Brazilian Nanotechnology National Laboratory, Brazilian Center for Research in Energy and Materials (LNNano/CNPEM), 13083-100, Campinas, SP, Brazil}

\author{Gabriel R. Schleder \orcid{0000-0003-3129-8682}}
\email[]{gabriel.schleder@lnnano.cnpem.br}
\affiliation{Brazilian Nanotechnology National Laboratory, Brazilian Center for Research in Energy and Materials (LNNano/CNPEM), 13083-100, Campinas, SP, Brazil}
\affiliation{Universidade Federal do ABC (UFABC), 09210-580, Santo André, São Paulo, Brazil}

\begin{abstract}

Fourier-transform infrared (FTIR) spectroscopy is widely used for materials characterization, yet interpreting absorption bands often requires consulting dispersed scientific literature. The variability and ambiguity of reported spectral assignments further challenge this task. Here, we introduce Spectra-Expert, a large-language-model-based framework that transforms literature-reported FTIR knowledge into structured, traceable information. The document inventory comprised 7,907 open-access PDFs focused primarily on carbon-based nanomaterials, yielding 1,044,201 unique paragraphs. After candidate preparation and range filtering, four LLM judges unanimously classified 64,280 of 81,472 properties (78.90\%) as supported by the source text, yielding 65,595 numerical FTIR observations. For graphene oxide, 61.8\% of sources near 1620 cm$^{-1}$ report C=C assignments, compared with 6.6\% reporting adsorbed or absorbed water, while 35.3\% of sources near 1220 cm$^{-1}$ report explicit epoxide assignments and none contain retained assignments explicitly referring to sulfates or organosulfates. An accompanying public web interface, together with the open-source code and dataset, allows researchers to compare experimental spectra with literature-derived assignments and retrieve supporting references. Rather than providing definitive peak identifications, Spectra-Expert provides a scalable foundation for evidence-based spectral interpretation and the critical assessment of spectroscopic knowledge in materials science.

\end{abstract}

\keywords{FTIR spectroscopy, scientific information extraction, large language models, materials informatics}

\maketitle

\section{Introduction}

The rapid growth of scientific literature has created a bottleneck in the organization, interpretation, and reuse of domain-specific knowledge \cite{hanson2024strain}. Experimental results and domain-specific findings are often reported in unstructured formats such as text, tables, and figures, making their extraction at scale challenging and time-consuming \cite{hira2024tetrahedron,gilligan2023rulefree}. Large language models (LLMs) can assist in interpreting scientific language and identifying domain-specific relationships within large bodies of text \cite{dagdelen2024structured,polak2024chatextract}. A rapidly growing application of LLMs in this context is the extraction of structured information from scientific literature, transforming reported findings into machine-readable representations that support large-scale analysis and programmatic reuse \cite{silva2024kep,gupta2024polymer,schillingwilhelmi2025chemical}.

In materials science, experimental characterization results are scattered across many publications and described using heterogeneous terminology and writing styles \cite{kononova2021textmining,duan2026materialsie}. Recent advances in scientific information extraction have demonstrated the potential of these methods to support dataset construction, semantic search, literature mining, knowledge graph construction, and data-driven discovery \cite{venugopal2024matkg,schillingwilhelmi2025chemical}. Earlier approaches include chemical text-mining toolkits, materials-domain language models, and relation extraction \cite{swain2016chemdataextractor,mavracic2021chemdataextractor,gupta2022matscibert,mullick2024matscire}. For example, an NLP-based pipeline has been used to extract polymer-property relationships from scientific abstracts \cite{shetty2023polymerpipeline}. With the development of generative LLMs, different strategies have been explored to extract increasingly complex relationships from scientific literature. Zheng et al. \cite{zheng2023chatgptchemistry} employed prompt engineering to extract synthesis conditions for metal--organic frameworks. Dagdelen et al. \cite{dagdelen2024structured} fine-tuned pre-trained LLMs for joint entity and relation extraction, while Polak and Morgan \cite{polak2024chatextract,polak2024modelagnostic} explored prompt-based extraction strategies incorporating follow-up questions to improve the reliability of extracted information. Gupta et al. \cite{gupta2024polymer} combined materials-specific named entity recognition with LLMs to extract polymer properties from full-text articles, whereas Yi et al. \cite{yi2024matablegpt} focused on extracting structured data from scientific tables. Da Silva et al. \cite{silva2024kep} proposed the Knowledge Extraction Pipeline (KEP), which combines LLM-based paragraph classification and information extraction to recover synthesis protocols for reticular materials. More recently, LLM-based approaches have explored the reconstruction of material synthesis routes through fine-tuning \cite{li2026knowledgereconstruction} and the use of multi-agent workflows with LLM-based assessment for extracting thermoelectric and structural properties \cite{ghosh2026agenticextraction}. Multi-agent approaches have also been extended to multimodal information extraction, combining information reported in text, tables, and scientific figures \cite{roy2026comproscanner,roy2026comproscannervlm}. These studies illustrate different strategies for addressing the challenges of domain adaptation, extraction reliability, and scalability in materials science.

\begin{figure*}[ht!]
    \centering  \includegraphics[width=\textwidth,height=0.5\textheight,keepaspectratio]{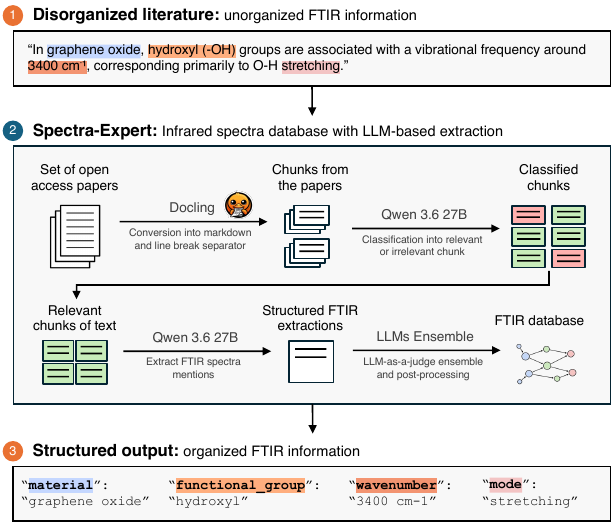}
    \caption{Overview of the Spectra-Expert workflow for extracting structured FTIR knowledge from scientific literature.
    Panel \textbf{1} illustrates the transformation of unstructured scientific text into machine-readable records containing material-specific FTIR information.
    Panel \textbf{2} summarizes the extraction pipeline, beginning with the conversion of scientific articles into Markdown using Docling, followed by paragraph-level segmentation. A Qwen3.6-27B language model classifies text chunks according to their FTIR relevance and extracts structured information from relevant passages.
    Following numerical filtering, four LLM judges assess the textual support of extracted properties. Only properties classified as \textit{supported} by all four judges are retained.
    The retained labels are subsequently canonicalized while preserving their original representations and bibliographic provenance.
    The resulting information is organized into a reusable knowledge base that supports literature-informed FTIR analysis and can serve as a basis for future knowledge graph construction, as shown in panel \textbf{3}.}
    \label{fig:method}
\end{figure*}

Fourier-transform infrared (FTIR) spectroscopy is a widely used characterization technique in materials science that provides molecular-level information through characteristic vibrational absorption bands. Although acquiring FTIR spectra is relatively straightforward, interpreting spectral signatures and assigning them to chemical bonds and functional groups remains labor-intensive and context-dependent \cite{coates2006ir,jung2023infrared}. Recent machine learning approaches have explored molecular structure elucidation directly from infrared spectra \cite{alberts2024infrared}, while open spectral libraries and computational tools have supported automated spectral identification and comparison \cite{cowger2025openspecy}. Recent approaches have also incorporated literature-derived guidance and structured chemical knowledge into infrared spectral analysis \cite{xie2026lumir,yu2026spectraltag}. However, systematically extracting material-specific FTIR assignments along with their supporting textual evidence from scientific publications remains a distinct, complementary task that is comparatively underexplored. Structuring these literature-reported FTIR assignments could therefore facilitate literature navigation and support spectral interpretation.

Recent efforts have already explored the construction of infrared spectroscopy databases from scientific literature, including the extraction of experimental lists of bands associated with molecular structures \cite{yabbarov2026irexp} and multimodal approaches combining textual information with spectral image data extracted from figures \cite{jiang2026infraredmining}. To the best of our knowledge, no previous LLM-based study has specifically focused on constructing a knowledge base of material-specific FTIR assignments. Such a resource could enable literature-informed spectral interpretation as well as investigations of recurring and even conflicting spectroscopic assignments.

Building on these previous studies, we propose Spectra-Expert, a straightforward LLM-based workflow for transforming literature-reported FTIR assignments into structured paragraph-level records containing material-specific properties, with an emphasis on carbon-based nanomaterials as a proof-of-concept subset. The workflow combines LLM-based classification and extraction, property-level assessment of textual support by an ensemble of four LLM judges, and canonicalization of extracted labels while retaining provenance. We use the resulting knowledge base to examine patterns in reported wavenumbers and material--assignment associations and provide a web interface to support the comparison of experimental spectra with literature-derived assignments. Together, these components provide a resource for literature-informed FTIR interpretation and further materials informatics studies.

\section{Methodology}

The following subsections describe the main stages of the Spectra-Expert workflow, including corpus preparation, FTIR knowledge extraction, prompt construction, and data post-processing.
As illustrated in Figure~\ref{fig:method}, the workflow begins with the conversion of scientific articles into machine-readable text, followed by paragraph-level segmentation and LLM-based classification to identify passages containing relevant FTIR information.
These passages are then processed to extract structured relationships between materials, wavenumbers, functional groups, and vibrational modes. The extracted properties then undergo post-processing, including numerical filtering, assessment of textual support using four LLM judges with a unanimous-support criterion, and label canonicalization.
Finally, the resulting records are consolidated into a structured knowledge base that preserves bibliographic provenance and enables the systematic exploration and reuse of literature-reported FTIR assignments.

\subsection{Corpus preparation}

The literature search was guided by a Scopus query combining FTIR and infrared-spectroscopy terms with carbon-based materials (including graphene, graphene oxide, carbon nanotubes, carbon black, and fullerenes), experimental characterization and synthesis terms, and nanomaterial-related expressions. The full search query and retrieval details are provided in the Supplementary Information. The resulting corpus comprised 7,907 processed open-access articles in PDF format, from which 1,133,265 paragraphs were extracted. Following paragraph deduplication, 1,044,201 unique paragraphs were submitted to classification.

\subsection{The extraction process}

The PDF documents were processed using a workflow consisting of document conversion, paragraph-level chunking, LLM-based relevance classification, and structured extraction from FTIR-relevant paragraphs.

Throughout this work, a \textit{record} denotes the structured output associated with one paragraph. A \textit{property} denotes one FTIR assignment for one material within a record. A property may yield zero, one, or multiple numerical observations. A \textit{numerical observation} is a parsed literature-reported wavenumber value, rather than an independent experimental spectrum or measurement. Numerical observations are the unit used for quantitative analysis and visualization.

First, PDF files were converted into Markdown using IBM's Docling tool \cite{livathinos2025docling}, producing machine-readable text for downstream processing.

Following document conversion, the Markdown text was divided into paragraph-level chunks at paragraph separators (\verb|\n\n|). This segmentation was chosen to preserve the local context in which FTIR bands, materials, and assignments are commonly described, while keeping the inputs to classification and extraction manageable \cite{gupta2024polymer}. 

Classification and extraction were performed using a local Qwen3.6-27B language model (\texttt{qwen3.6:27b}) \cite{qwen36_27b}, selected to accommodate the memory and inference constraints of the available NVIDIA L40 GPU. Further details on computational resources and inference settings are provided in the Supplementary Information.

In the classification stage, each paragraph was labeled as relevant or irrelevant according to whether it contained FTIR characterization information, including reported relationships between absorption bands, material identities, and spectroscopic assignments. Only relevant paragraphs were forwarded to extraction, limiting subsequent processing to paragraphs with a high probability of containing FTIR-related content.

During extraction, the model was prompted to generate one structured record per relevant paragraph, with material-specific FTIR properties represented according to a predefined JSON schema. The outputs were consolidated into structured JSON files for subsequent evaluation and analysis \cite{silva2024kep,gupta2024polymer}.

Because the classification and extraction stages require task-specific instructions and structured output generation, prompt design was an important component of the workflow. The prompts are described in the following subsection \cite{polak2024chatextract,silva2024kep}.

\subsection{Prompt construction and structure}

Both stages used task-specific prompts developed iteratively to address specialized FTIR terminology, ambiguous assignments, and structured-output requirements \cite{polak2024chatextract}.

Both prompts followed a few-shot strategy and were iteratively refined with the assistance of subject-matter experts (SMEs) in FTIR characterization of carbon-based materials. The initial development set comprised five articles whose FTIR characterization results were familiar to the SMEs. Examples and instructions were adjusted based on the comparison between the extracted records and the expected assignments. The resulting prompts were subsequently checked on additional articles not used during prompt development before being applied to the full corpus \cite{brown2020fewshot}. The complete classification and extraction prompts are provided in the Supplementary Information.

The classification and extraction prompts were organized into five components, as in the prompt structure described by da Silva et al. \cite{silva2024kep}: \textit{Persona}, \textit{Task}, \textit{Instructions}, \textit{Schema}, and \textit{Examples}. Each component was adapted to the objective of the corresponding task.

The \textit{Persona} section specified the model's role as a scientific assistant for FTIR characterization. The \textit{Task} section defined either the classification of paragraphs as relevant or irrelevant or the structured extraction of FTIR knowledge from relevant paragraphs. The \textit{Instructions} section provided task-specific guidance and rules for handling edge cases.

\begin{figure*}[ht!]
    \centering
    \includegraphics[width=1\linewidth]{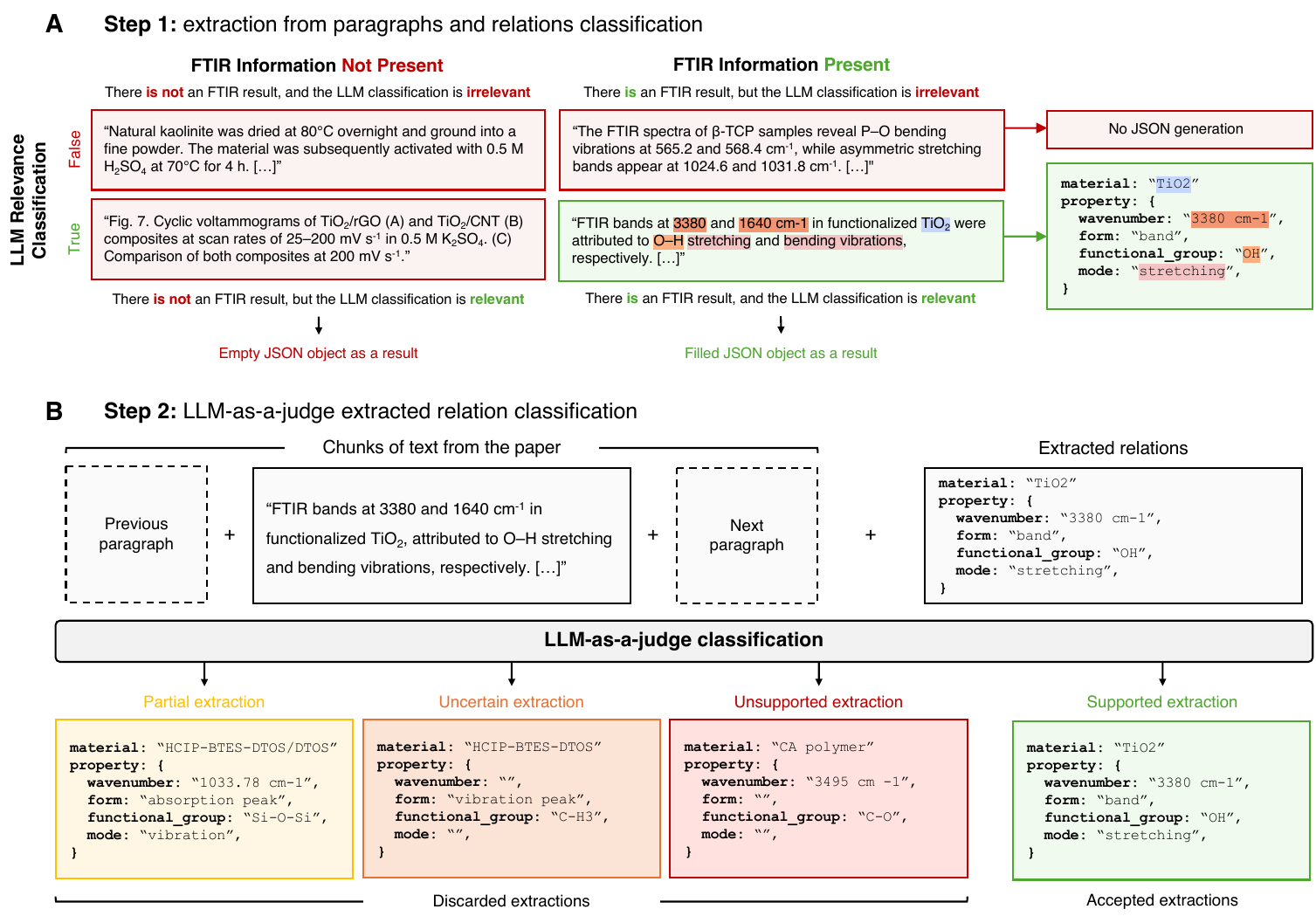}
    \caption{
    Representative examples of paragraph-level relevance classification, structured FTIR extraction, and LLM-based assessment of textual support.
    \textbf{A} Illustrative outcomes of the relevance-classification and extraction stages, including relevant and irrelevant passages and their corresponding structured outputs.
    \textbf{B} Assessment of textual support for extracted properties using the target paragraph and its preceding and following paragraphs. The four verdict categories are illustrated using representative examples from the corpus, with the \textit{partial}, \textit{uncertain}, and \textit{unsupported} examples originating from separate source passages. Only properties receiving unanimous \textit{supported} verdicts across all four LLM judges are retained.}
    \label{fig:classification_examples}
\end{figure*}

For classification, the model was instructed to identify paragraphs containing FTIR characterization results and to disregard unrelated spectroscopic techniques, methodological descriptions, and instrumental parameters without spectral interpretation. For extraction, the instructions focused on relationships among materials, wavenumbers, and assignment labels, including incomplete peak assignments and implicit spectral interpretations. Both prompts specified the required JSON output format.

Both prompts used predefined output schemas. The classification schema specified a relevance label, whereas the extraction schema represented material--assignment--wavenumber relationships and retained provenance text indicating the passage from which information was extracted. These schemas were designed to improve output consistency and facilitate inspection of the extracted data \cite{silva2024kep,mavracic2021chemdataextractor,dagdelen2024structured}.

The extraction schema represents each relevant paragraph as one record containing material-specific FTIR properties. Each material may be associated with multiple properties. A property includes the reported wavenumber information (when available), spectral form (e.g., peak, band, or shoulder), assignment label, type of vibrational motion, reported source or interpretation, and supporting provenance text. The schema field described as the functional group may also contain bond-related labels, such as C--H or C=O, rather than chemically distinct functional groups. A property can yield zero, one, or multiple parsed numerical observations. Source-document and paragraph information is retained to trace a property to its supporting context.

Finally, the \textit{Examples} section implemented few-shot prompting through handcrafted examples inspired by FTIR characterization paragraphs in the literature. Classification examples illustrated relevant and irrelevant paragraphs, while extraction examples demonstrated the expected structured output. The examples were intended to clarify the requested input--output behavior across heterogeneous scientific documents \cite{polak2024chatextract}.

\subsection{Data post-processing}

Following extraction, candidate properties underwent selective reruns where necessary, wavenumber-range filtering, and review by an ensemble of four LLM judges. Labels associated with retained properties were then canonicalized, and numerical observations were prepared for quantitative analysis \cite{zheng2023judge,yang2026materialsreview}. The reruns targeted structurally incomplete outputs, particularly missing material identification. Canonicalization reduced textual variation while preserving the original labels and provenance. %

Before LLM-as-a-judge evaluation, a deterministic range filter was applied to the extracted wavenumbers. If a parsed wavenumber in a property was below 200~cm$^{-1}$ or above 5000~cm$^{-1}$, the property was excluded from the candidate dataset. These thresholds were selected as conservative plausibility limits to remove possible typographical errors, shift descriptions, or out-of-scope extractions.

The remaining candidate properties were evaluated using four LLM judges: GPT-OSS-120B (\texttt{gpt-oss:120b}) \cite{openai2025gptoss}, K2-Horizon-7B and K2-Horizon-36B-A4B \cite{k2horizon2026}, and Gemma 4 26B-A4B \cite{gemma2026technical}. These models were selected to cover different parameter counts, architectures, and general capabilities, allowing us to investigate the sensitivity of textual-support assessment to model choice. The judges used the same evaluation prompt and candidate properties. For each property, each model received the extracted material, assignment label, reported wavenumber information (when available), and associated fields, together with the preceding, target, and following paragraphs from the source document. The models assessed whether the populated fields were supported by the supplied textual context. The judge prompt and inference settings are provided in the Supplementary Information.

Each judge assigned one of four verdicts to each property: \textit{supported}, \textit{partial}, \textit{unsupported}, or \textit{uncertain}. The review also recorded issue labels, an evidence quotation, the paragraph segment containing the evidence, and a confidence level. Decisions were stored in JSONL files and matched across models using stable property identifiers.

At least three of the four models agreed on the verdict for 93.59\% of the properties, with unanimous agreement in 79.15\% of the cases. Despite differences in model size and capabilities, the high overall agreement and similar retention rates suggest that using individual judges may preserve the broad qualitative trends of the resulting knowledge base. Further quantitative and qualitative analyses of these disagreements are provided in the Supplementary Information.

Nevertheless, to increase confidence in the textual support of the retained properties, we adopted a conservative selection criterion, retaining only properties classified as \textit{supported} by all four judges. This criterion reduces dependence on individual model judgments but may exclude valid assignments due to model disagreements. Agreement among judges indicates model-assessed textual grounding and specific analyses are reported in the Supplementary information.

After judge-based selection, material and assignment labels were canonicalized using deterministic rules for capitalization, Unicode characters, hyphenation, and whitespace, followed by predefined dictionary-based aliases. Extracted labels for vibrational motion were mapped to broader vibrational-mode families while preserving the original movement field. Parsed numerical observations were restricted to the inclusive 200--5000~cm$^{-1}$ range.

Exhaustive manual verification of the extracted properties would require substantial effort from FTIR specialists, particularly when assignments are ambiguous or described collectively. To address this limitation and improve reliability, we combined SME-guided prompt development with a unanimous-support criterion across four LLM judges, while preserving bibliographic provenance. We recognize that correlated errors among judges remain possible. However, the combination of SME-guided prompt development, deterministic filtering, unanimous support across different model families, and comparisons with experimental spectra provides complementary checks on the resulting knowledge base. The scale of the dataset further enables the identification of recurring spectroscopic patterns beyond individual extracted properties.

\section{Results}

This section reports the resulting FTIR knowledge base and explores patterns in the literature-derived numerical observations.

\subsection{The FTIR extraction knowledge base}

\begin{figure*}[ht!]
    \centering
    \includegraphics[width=1\linewidth]{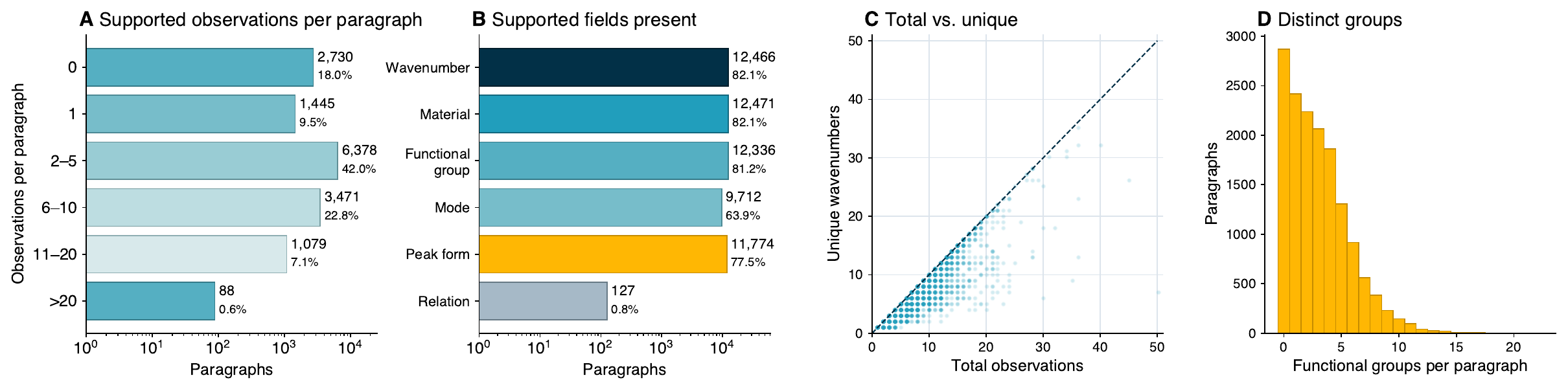}
    \caption{Paragraph-level summary of unanimously supported FTIR information across all 15,191 extraction records.
    \textbf{A} Distribution of retained numerical observation counts per record, including records with zero retained numerical observations.
    \textbf{B} Number and percentage of records containing each supported schema field, where \textit{Relation} denotes wavenumber inequality annotations.
    \textbf{C} Relationship between the total number of numerical observations and the number of distinct wavenumbers per record. The dashed diagonal ($y=x$) indicates records with no repeated wavenumber values.
    \textbf{D} Distribution of the number of distinct nonmissing canonical functional-group labels associated with numerical observations per record.
    All panels consider the 15,191 extraction records. Percentages in panels A and B use this total as the denominator.}
    \label{fig:2}
\end{figure*}

The 7,907 scientific documents in the inventory were processed yielding 1,044,201 unique paragraphs for classification. The extraction dataset comprised 15,191 paragraph-level records (1.45\% of the unique paragraphs). After candidate preparation and range filtering, all four judges evaluated the same 81,472 FTIR properties. Of these, 64,280 (78.90\%) received a \textit{supported} verdict from all four judges and were retained across 12,471 paragraph-level records and 7,027 distinct source identifiers. The 64,090 retained properties with at least one in-range numerical observation yielded 65,595 numerical FTIR observations associated with 7,025 distinct source identifiers. Eight parsed values were excluded by the numerical range filter, and 190 retained properties yielded no in-range numerical observations. Aggregating repeated observations yielded 65,049 rows. Figure~\ref{fig:classification_examples} illustrates representative outcomes of classification and extraction.

Figure~\ref{fig:2} provides a paragraph-level overview of the distribution of extracted FTIR information. The comparison of total observations, unique wavenumbers, and functional-group labels illustrates how the extraction schema accommodates multiple properties within a paragraph while preserving their respective material and chemical associations. The schema also accommodates partially specified assignments when contextual attributes are missing.

\begin{figure*}[ht!]
    \centering
    \includegraphics[width=\textwidth,height=0.72\textheight,keepaspectratio]{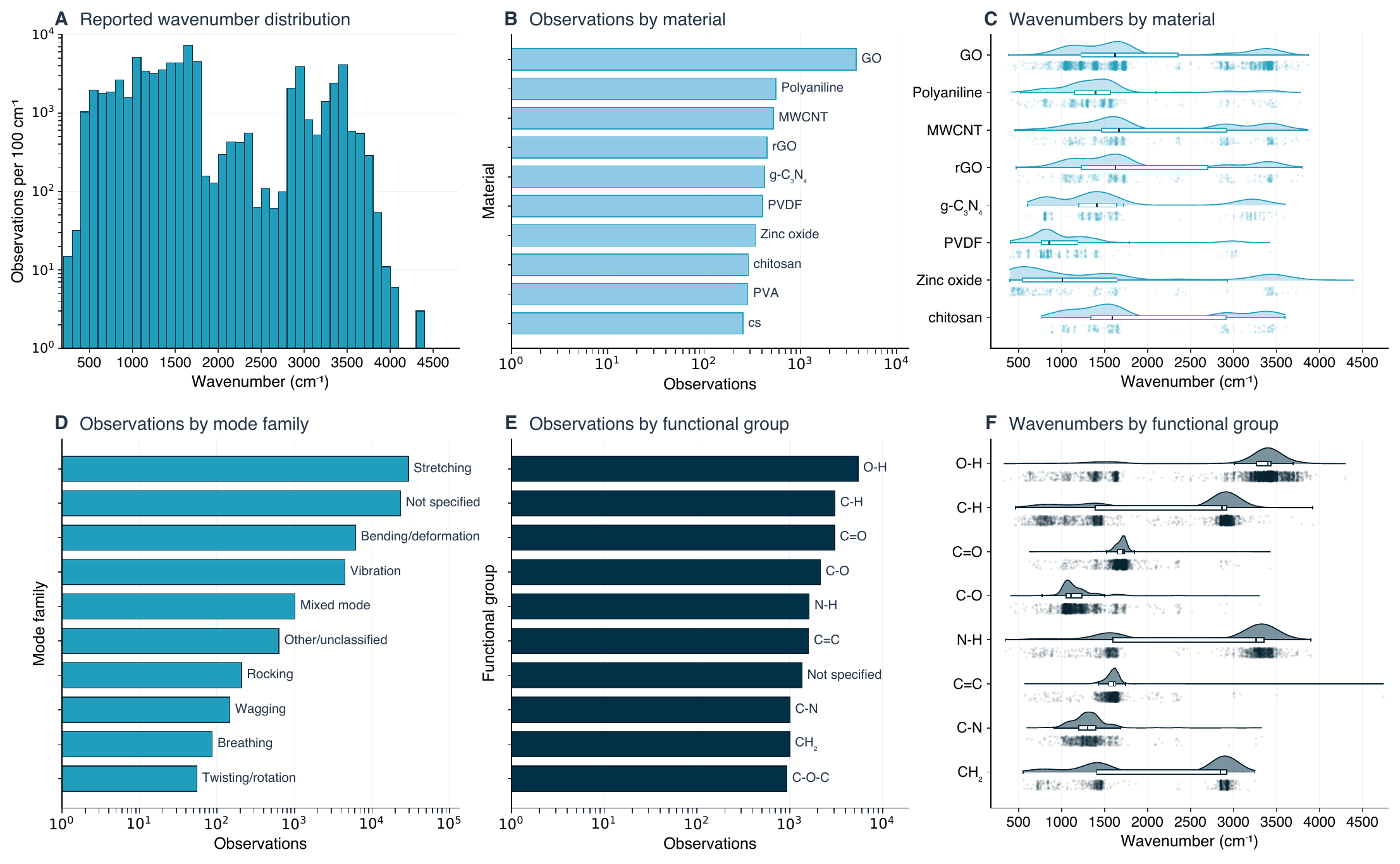}
    \caption{Distributions of the 65,595 unanimously supported numerical FTIR observations extracted by Spectra-Expert.
    \textbf{A} Distribution of reported wavenumbers in 100~cm$^{-1}$ bins across the observed spectral range of 200--4743~cm$^{-1}$.
    \textbf{B} Observation counts for the ten most frequently represented canonical materials.
    \textbf{C} Wavenumber distributions for the eight most frequently represented materials, shown as kernel density estimates, boxplots, and individual observations.
    \textbf{D} Observation counts for the ten most frequent vibrational-mode categories. The \textit{Not specified} category corresponds to missing vibrational-mode labels, whereas \textit{Other/unclassified} comprises labels that do not match any predefined mode-family rule.
    \textbf{E} Observation counts for the ten most frequently reported functional-group and bond-related labels.
    \textbf{F} Wavenumber distributions for the eight most frequent specified functional-group and bond-related labels.
    Count axes in panels A, B, D, and E are displayed on a logarithmic scale.}
    \label{fig:functional_group_wavenumber}
\end{figure*}

Canonicalization standardized capitalization, Unicode characters, spacing, hyphenation, and predefined aliases while preserving original labels. The normalized functional-group labels reflect primarily surface-level textual normalization rather than chemically distinct functional-group classes. Extracted vibrational-mode labels were mapped to ten mode families using predefined rules. Labels matching multiple specific families were recorded as mixed, labels matching no rule as unclassified, and absent labels as missing. Missing labels were tracked separately. All 65,595 numerical observations lie between 200 and 4743~cm$^{-1}$, within the adopted 200--5000~cm$^{-1}$ range.

Figure~\ref{fig:functional_group_wavenumber} illustrates distributions of literature-derived numerical FTIR observations, with the representation of materials influenced by the query's emphasis on carbon-based nanomaterials.

The model was instructed to leave fields empty when the corresponding associations could not be confidently identified, to reduce the risk of hallucinations \cite{alansari2026hallucination}. Missing fields may reflect omissions in the source text or limitations of the extraction process.

\begin{figure*}[ht!]
    \centering
    \includegraphics[width=\textwidth,height=0.72\textheight,keepaspectratio]{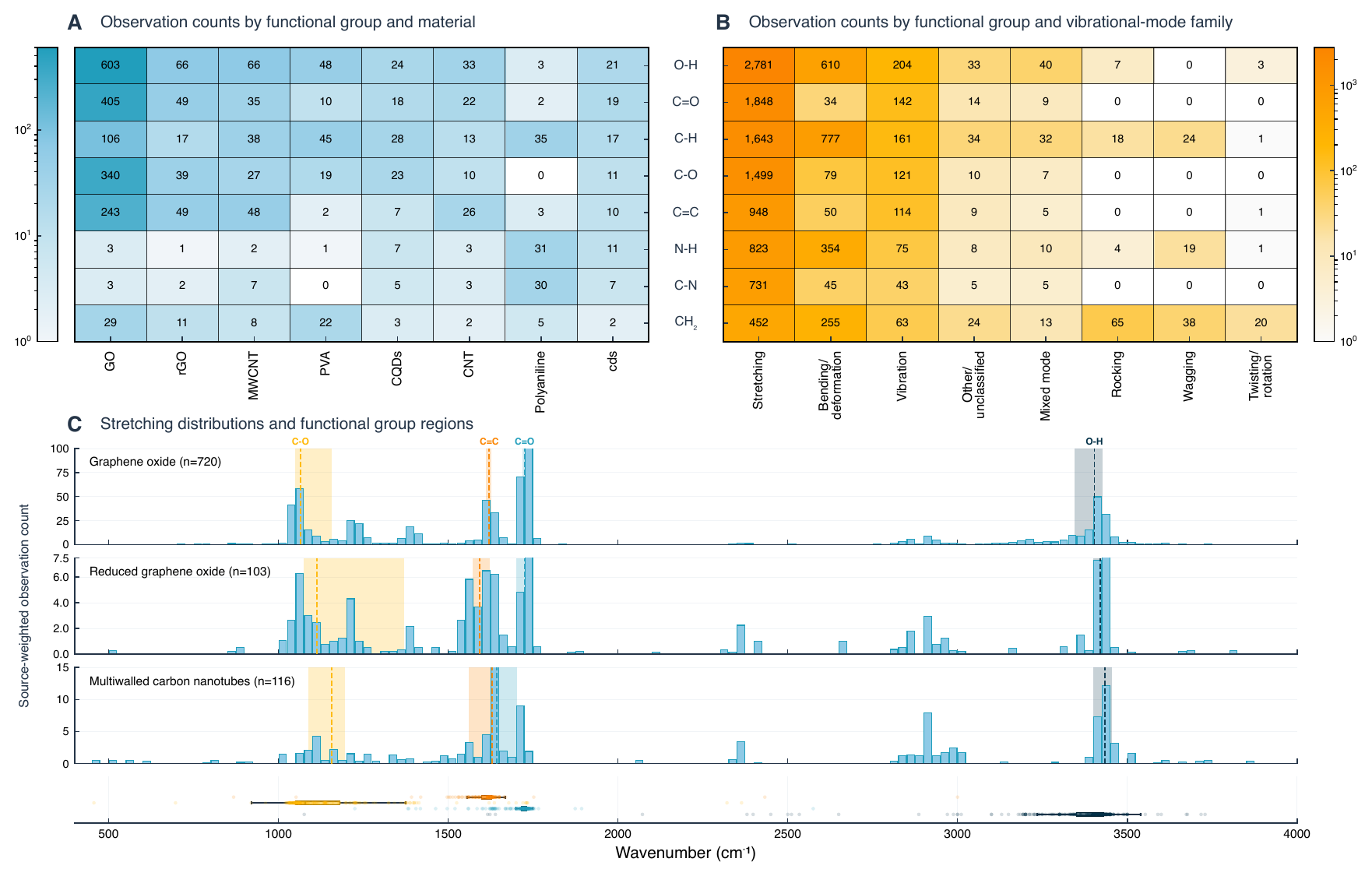}
    \caption{Relationships between materials, spectral assignments, and vibrational modes in the Spectra-Expert knowledge base.
    \textbf{A} Heatmap of numerical observation counts for selected materials and eight functional-group or bond-related labels (CQDs: carbon quantum dots).
    \textbf{B} Heatmap showing the distribution of these assignment labels across vibrational-mode families. Cell colors in panels A and B indicate observation counts on a logarithmic scale.
    \textbf{C} Source-weighted distributions of reported wavenumbers associated with stretching vibrations for graphene oxide (GO), reduced graphene oxide (rGO), and multiwalled carbon nanotubes (MWCNTs). Each source contributes a total weight of one per material, distributed equally across its eligible observations in 25~cm$^{-1}$ bins. Values of $n$ indicate the number of distinct sources. Vertical dashed lines, shaded bands, and the corresponding boxplots summarize reference stretching distributions for C--O, C=C, C=O, and O--H assignments.}
    \label{fig:material_functional_group_patterns}
\end{figure*}

The distribution of reported wavenumbers (Fig.~\ref{fig:functional_group_wavenumber}A) shows prominent concentrations in the 900--1800 and 2850--3600~cm$^{-1}$ regions. These ranges are broadly consistent with commonly reported FTIR assignments in graphene-based materials, including C--O and C=O-related vibrations at lower wavenumbers, C--H stretching around 2850--3000~cm$^{-1}$, and O--H stretching at higher wavenumbers \cite{alves2024graphene,alzate2018graphene,
mathioudakis2025graphene,diniz2026graphene,
fryczkowski2026graphene}.

\begin{figure*}[ht!]
    \centering
    \includegraphics[width=\textwidth,height=0.72\textheight,keepaspectratio]{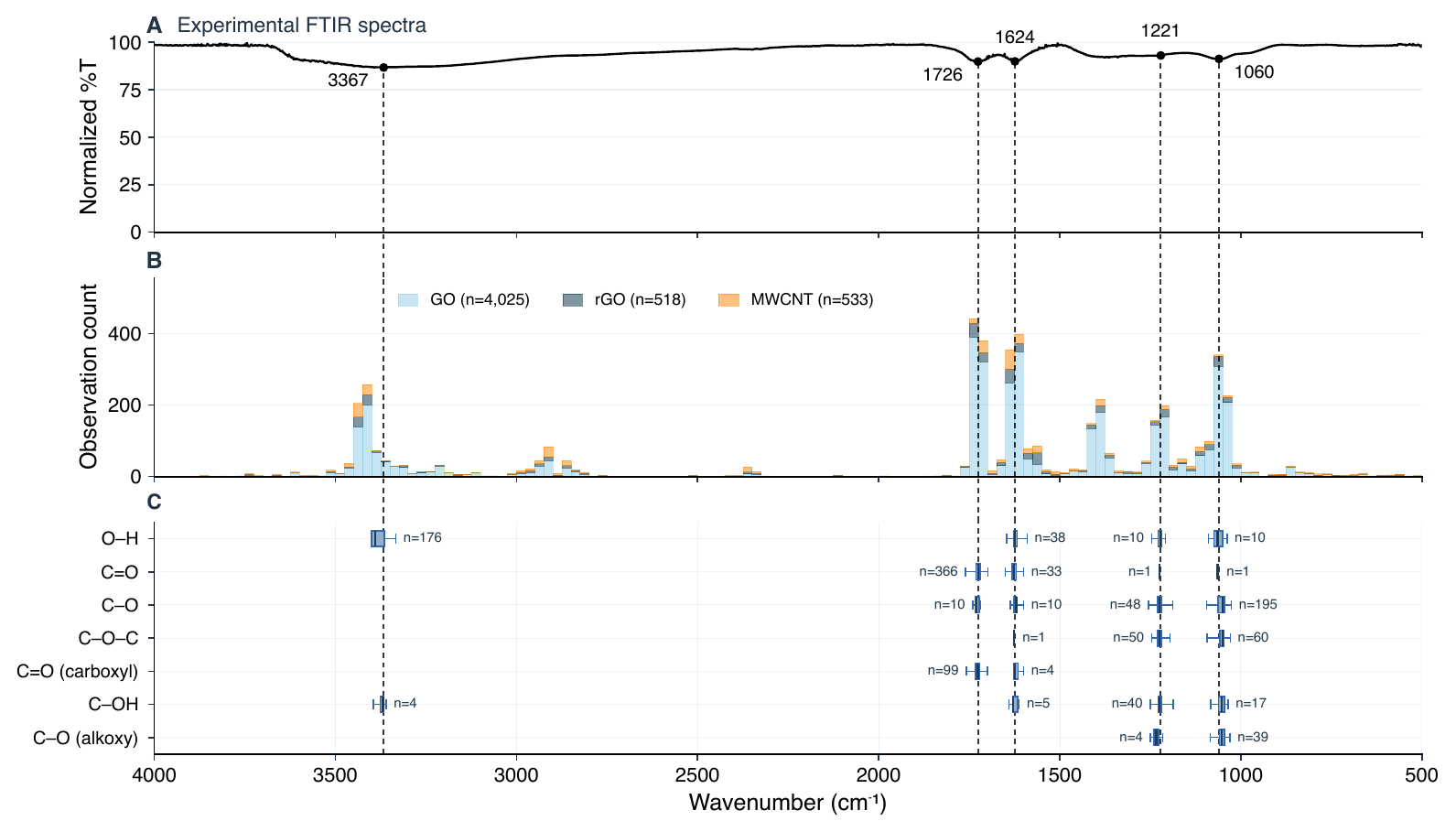}
    \caption{Literature-informed interpretation of an experimental graphene oxide FTIR spectrum using the Spectra-Expert knowledge base.
    \textbf{A} Experimental ATR-FTIR spectrum of graphene oxide (GO) displayed as normalized transmittance, with spectral guides at 3367, 1726, 1624, 1221, and 1060~cm$^{-1}$ \cite{meira_2026}.
    \textbf{B} Stacked distributions of literature-reported wavenumber observations for graphene oxide (GO), reduced graphene oxide (rGO), and multiwalled carbon nanotubes (MWCNTs) within the displayed spectral range of 4000--500~cm$^{-1}$. Only scalar and list-valued observations without inequality annotations are included, excluding interval midpoints.
    \textbf{C} Literature-reported assignments for seven selected oxygen-containing GO assignment categories within $\pm35$~cm$^{-1}$ of the selected spectral guides. Boxplots summarize source-level median wavenumbers, with boxes spanning the interquartile range, central lines indicating medians, and whiskers extending to the minimum and maximum values. Labels $n$ indicate the number of numerical observations before grouping by source. Displayed assignment categories are mutually exclusive at the observation level.
    Vertical dashed lines indicate selected experimental spectral features and the literature reference at 1221~cm$^{-1}$.}
    \label{fig:go_literature_comparison}
\end{figure*}

Beyond their relative frequencies, the wavenumber distributions in Figs.~\ref{fig:functional_group_wavenumber}C and~\ref{fig:functional_group_wavenumber}F show that the same material or assignment label can be associated with a range of reported wavenumbers rather than a single characteristic value. Such variability may reflect differences in local chemical environments, hydrogen bonding, hydration, oxidation degree, and sample preparation conditions, all of which can influence FTIR band positions and shapes \cite{mathioudakis2025graphene,gudarzi2025organosulfate,fryczkowski2026graphene}. In graphene-based materials, structural and chemical changes during reduction, as well as interactions between electronic states and vibrational modes, have been shown to influence infrared spectral features \cite{bagri2010reduction,acik2010infrared}. Such contextual factors may not be explicitly mentioned in the source paragraphs or captured by the extraction schema. Furthermore, broad assignment labels may encompass distinct chemical environments or vibrational contributions, adding to the heterogeneity of literature-reported wavenumbers \cite{dimiev2026critical}.

\subsection{Landscape and Trends in the FTIR Literature}

We examined which material--assignment associations were most frequently represented in the numerical observations and then compared reported wavenumber distributions across graphene oxide (GO), reduced graphene oxide (rGO), and multiwalled carbon nanotubes (MWCNTs).

Figure~\ref{fig:material_functional_group_patterns} shows how numerical observations are distributed across selected materials and labels in the functional-group field. The matrix highlights frequently reported associations, including O--H, C=O, and C--O assignments for graphene oxide. These associations are consistent with the extensive characterization of oxygen-containing functional groups in graphene oxide in the literature \cite{alves2024graphene,moazzeni2025oxidation}. It is important to highlight, however, that the observation counts reflect the frequency of literature-reported assignments rather than the relative abundance of functional groups in the materials.

The relationship between assignment labels and vibrational-mode families (Fig.~\ref{fig:material_functional_group_patterns}B) further highlights the predominance of stretching assignments, particularly for O--H and C=O. Other labels, such as C--H, also exhibit a substantial number of bending/deformation assignments, illustrating how the database can capture different types of vibrational modes associated with similar chemical labels.

Finally, Figure~\ref{fig:material_functional_group_patterns}C compares literature-reported stretching distributions for GO, rGO, and MWCNTs. The distributions exhibit concentrations of observations in spectral regions commonly associated with C--O, C=O, and O--H vibrations, consistent with their frequent discussion in the characterization of graphene-derived and functionalized carbon materials \cite{alves2024graphene,huynh2020mwnt}. Nevertheless, frequently reported assignments are not necessarily experimentally validated, as demonstrated by recent critical analyses of graphene oxide spectroscopy \cite{dimiev2026critical}. Therefore, the illustrated associations reflect how the database can be used for an overall assessment of the FTIR literature on carbon-based nanomaterials, rather than for direct peak assignment.

\subsection{Literature-informed FTIR Interpretation:\\Opportunities and Limitations}

Figure~\ref{fig:go_literature_comparison} illustrates how the Spectra-Expert knowledge base can support the interpretation of experimental FTIR spectra by placing observed spectral features in the context of literature-reported assignments. The representative spectrum in Fig.~\ref{fig:go_literature_comparison}\textbf{A} exhibits characteristic features near 3367, 1726, 1624, 1221, and 1060 cm$^{-1}$, while the remaining panels summarize the corresponding distributions of reported wavenumbers and assignment labels for GO, rGO, and MWCNTs. These distributions provide an overview of the spectral regions most frequently discussed for these materials and the diversity of interpretations associated with them. 

\begin{figure}[ht!]
    \centering
    \includegraphics[width=\columnwidth]{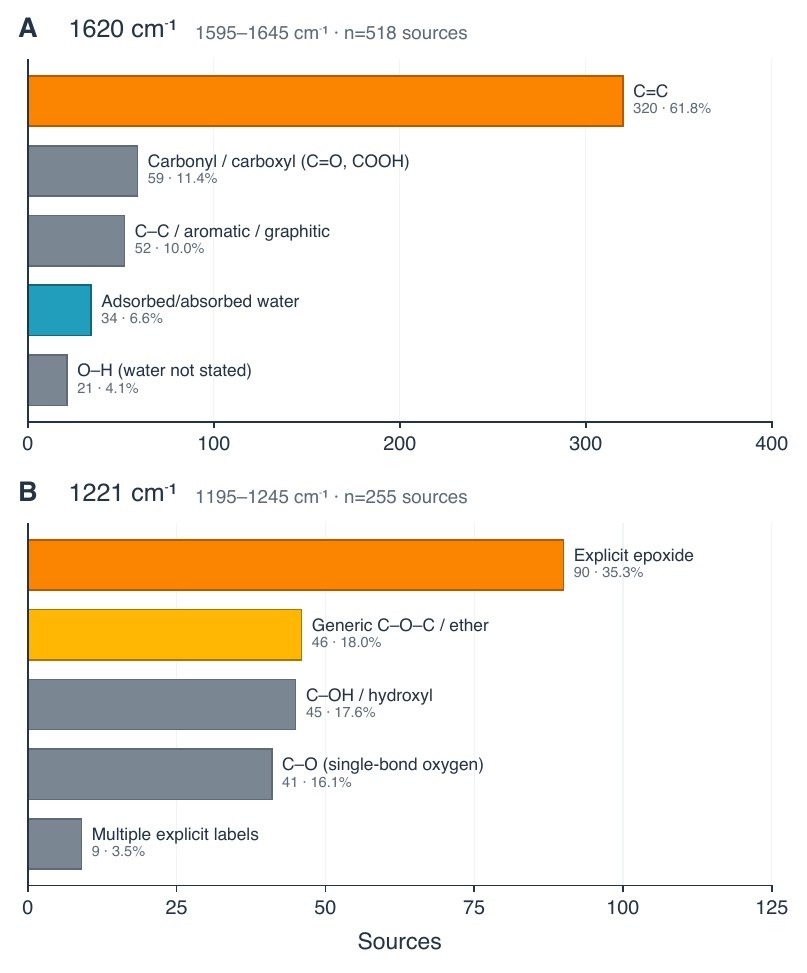}
    \caption{Distribution of literature-reported FTIR assignments for graphene oxide in two spectral regions discussed in recent critical studies \cite{brusko2024infrared,dimiev2026critical}.
    \textbf{A} Assignment categories within 1595--1645~cm$^{-1}$, centered at 1620~cm$^{-1}$ ($n=518$ distinct sources), highlighting the conventional C=C assignment (orange) and the adsorbed/absorbed water assignment (teal).
    \textbf{B} Assignment categories within 1195--1245~cm$^{-1}$, centered at 1220~cm$^{-1}$ and encompassing the experimental feature near 1221~cm$^{-1}$ ($n=255$ distinct sources), highlighting explicit epoxide (orange) and generic C--O--C/ether (yellow) assignments.
    Bars indicate the number of distinct source identifiers associated with each category, with percentages calculated relative to all sources in the corresponding window.
    The \textit{Other} category includes sources with at least one assignment outside the five main categories in each panel.
    A source may contribute to multiple categories; therefore, percentages need not sum to 100\%.
    No retained assignments explicitly referring to sulfate, organosulfate, or S=O were identified among the 255 sources in panel B.
    Counts represent extracted literature assignments rather than independently validated spectral identifications.}
    \label{fig:go_assignment_consistency}
\end{figure}

Brusko et al. \cite{brusko2024infrared} and Dimiev et al. \cite{dimiev2026critical} have challenged conventional FTIR assignments for graphene oxide (GO). In particular, they associate the band near 1620~cm$^{-1}$ predominantly with bending vibrations of adsorbed water rather than C=C stretching, while the band near 1220~cm$^{-1}$ has been associated with covalently bound sulfates rather than epoxy groups in sulfate-containing GO.
Interestingly, the absorption feature near 1221~cm$^{-1}$ in the experimental GO spectrum (Fig.~\ref{fig:go_literature_comparison}A) is consistent with the proposed sulfate assignment, particularly considering the sulfuric-acid-based synthesis route. However, the band position alone is not necessarily sufficient to establish this assignment.

To investigate how these interpretations are represented in the literature, we analyzed GO assignments extracted by Spectra-Expert within two spectral windows (Fig.~\ref{fig:go_assignment_consistency}): 1595--1645~cm$^{-1}$ near 1620~cm$^{-1}$ and 1195--1245~cm$^{-1}$ near 1221~cm$^{-1}$. Notably, none of the 255 sources represented within this spectral window contained extracted assignments explicitly referring to sulfate, organosulfate, or S=O. The dominant assignment categories remained unchanged across different
spectral window widths in an observation-level sensitivity analysis,
as detailed in the Supplementary Information.

The interpretation of FTIR spectra is particularly challenging for GO because of overlapping vibrational contributions, adsorbed species, and differences in sample preparation. These examples demonstrate that frequently reported assignments do not necessarily represent experimentally validated interpretations. Consequently, the value of a literature-derived database lies not only in identifying possible assignments but also in exposing the range of interpretations associated with a given spectral feature.

An additional limitation arises from the nature of literature-derived knowledge itself. Spectra-Expert extracts and organizes assignments as reported by the original authors, meaning that the resulting database necessarily inherits uncertainties, inconsistencies, and potential systematic errors present in the source publications. Moreover, differences in synthesis routes, oxidation degrees, sample hydration, and measurement conditions can contribute to variations in reported spectral features. These effects, together with the unequal representation of different materials in the corpus, limit direct comparisons between aggregated GO, rGO, and MWCNT distributions. The unanimous-support criterion assesses whether extracted properties are supported by the source text, but does not independently establish the physical correctness of their spectroscopic interpretation.

Nevertheless, preserving the original assignments alongside their bibliographic provenance provides an opportunity to investigate such discrepancies systematically. Rather than treating the most frequently reported assignment as definitive, Spectra-Expert enables users to retrieve competing interpretations, examine their supporting sources, and identify spectral regions requiring additional experimental evidence. This establishes the knowledge base as a resource for literature-informed hypothesis generation and critical assessment of FTIR assignments, while emphasizing the importance of complementary characterization techniques for resolving ambiguous spectral features.

These limitations highlight the importance of providing access not only to literature-reported spectral assignments but also to their underlying evidence. To facilitate this process, we developed the publicly accessible \href{https://cnpem.github.io/spectra-expert/}{Spectra-Expert web interface}, which enables researchers to compare uploaded experimental FTIR spectra with literature-derived assignments. Users can select reference materials, filter functional-group labels, and investigate specific spectral regions using adjustable wavenumber windows. Candidate assignments are organized according to their occurrence in the literature, allowing users to inspect the corresponding bibliographic references and export selected observations in CSV format. Rather than providing definitive peak identifications based on the frequency of reported assignments, Spectra-Expert supports a provenance-aware interpretation workflow in which users can examine the original sources and critically assess their relevance to a given experimental spectrum. Further details on the interface, its data processing, and available functionalities are provided in the Supplementary Information.

\section{Conclusion}

We developed Spectra-Expert, an LLM-based workflow, to transform literature-reported FTIR characterization knowledge into structured, machine-readable records with material-specific assignments and bibliographic provenance. From 7,907 processed open-access PDF documents, the workflow retained 64,280 properties unanimously supported by four LLM judges, yielding 65,595 numerical FTIR observations across 12,471 paragraph-level records. These results demonstrate the feasibility of organizing large volumes of dispersed spectroscopic information into a structured and traceable knowledge base.

Beyond data extraction, Spectra-Expert enables a systematic exploration of literature-reported relationships between materials, vibrational assignments, and wavenumbers. The analysis of graphene oxide, reduced graphene oxide, and multiwalled carbon nanotubes illustrates how the resulting database can support spectral interpretation while highlighting the variability and potential ambiguity of reported assignments. Through the accompanying web interface, researchers can compare experimental FTIR spectra with literature-derived assignments and retrieve the corresponding references, facilitating evidence-based exploration rather than relying exclusively on conventional peak-assignment tables.

Importantly, the reliability of literature-derived knowledge remains constrained by the quality and consistency of the original publications. Although the proposed workflow requires unanimous textual support across four LLM judges, it does not independently validate extraction accuracy or spectroscopic correctness. Therefore, frequently reported assignments should not necessarily be interpreted as experimentally established relationships. By preserving bibliographic provenance, Spectra-Expert provides a foundation for critically examining these interpretations and identifying areas requiring further experimental investigation. Future developments may include extending the framework to other spectroscopic techniques, comparing different LLMs, and developing broader extraction schemas to capture contextual information that can affect FTIR assignments, such as local chemical environments, hydrogen bonding, hydration, oxidation degree, or sample preparation conditions.

\section*{Data and Software Availability}
The Spectra-Expert source code is available at the repository: \url{https://github.com/cnpem/spectra-expert-kg}, and archived at \url{https://doi.org/10.5281/zenodo.25562218} \cite{zenodo_software}.
The Spectra-Expert dataset is released on Zenodo under CC BY 4.0 at \url{https://doi.org/10.5281/zenodo.24487360} \cite{zenodo_dataset}. 
The Spectra-Expert web interface is publicly accessible at \url{https://cnpem.github.io/spectra-expert/}, allowing users to explore FTIR assignments derived from the literature and compare them with experimental spectra.

Although excerpts from the source publications were used during extraction and textual-support assessment, verbatim excerpts are not redistributed in the public dataset or the web interface. Source paragraphs and evidence excerpts were omitted for those purposes. Publication DOIs are provided in the bibliographic mapping and linked through stable source identifiers.

\begin{acknowledgments}
The authors acknowledge financial support from the São Paulo Research Foundation (FAPESP) under grants 2024/22392-2, 2024/00989-7, and 2023/13081-0; the National Council for Scientific and Technological Development (CNPq) under grants 422069/2023-0 and 313301/2025-5; and CNPq--INCT (National Institute of Science and Technology on Materials Informatics) under grant 371610/2023-0.
The authors acknowledge the National Laboratory for Scientific Computing (LNCC/MCTI, Brazil) for providing HPC resources of the SDumont supercomputer, which have contributed to the research results reported within this paper.
The authors thank Diego Stefani Teodoro Martinez and Romana Petry for their contributions to the development of this project, and Manoel Messias Coutinho Meira for providing the experimental GO FTIR spectrum.
\end{acknowledgments}

\bibliography{references} %
\clearpage

\onecolumngrid\clearpage


\section*{Supplementary material}

# Supplementary Information
# Spectra-Expert: A Literature-Derived Structured FTIR Knowledge Base for Materials Science Built with Large Language Models


Luiz Eduardo F. C. Lopes,[1,*] Giovanni Micaroni,[2,*] Pedro Henrique Machado Zanineli,[1,3] Marcelo Archanjo,[2] Bruno Focassio,[1,†] and Gabriel R. Schleder[1,3,‡]

[1] *Brazilian Nanotechnology National Laboratory, Brazilian Center for Research in Energy and Materials (LNNano/CNPEM), 13083-100, Campinas, SP, Brazil*
[2] *IBM Research Brazil, 04007-900, São Paulo, SP, Brazil*
[3] *Universidade Federal do ABC (UFABC), 09210-580, Santo André, São Paulo, Brazil*


## CONTENTS




[*] These authors contributed equally to this work.
[†] bruno.focassio@lnnano.cnpem.br
[‡] gabriel.schleder@lnnano.cnpem.br

# S1. CORPUS AND PUBLISHERS

We assembled the corpus from open-access PDFs retrieved through publisher collections and Unpaywall, deduplicating source identifiers before counting articles. For DOI-based records, we queried the host organization of the article's primary source in OpenAlex on June, 2026. Unpaywall served as an access route, not a publisher. Table S1 reports the distribution by publisher or source host, with a separate row for unresolved records.

The Scopus search used the following title, abstract, and keyword expression. The archived acquisition record does not preserve the retrieval date or any additional source-specific filters; these details require confirmation against the original search log.

```
TITLE-ABS-KEY(
  ("FTIR" OR "Fourier Transform Infrared" OR "infrared spectroscopy"
    OR "infrared spectra" OR "IR spectra")
  AND (graphene* OR "graphene oxide" OR "reduced graphene oxide"
    OR GO OR rGO OR "carbon black" OR fullerene*
    OR "carbon nanotube*" OR CNT OR MWCNT OR SWCNT OR carbon*)
  AND (experimental OR characterization OR spectr* OR synthesis OR material)
  AND nano*
)
```

TABLE S1. Unique source articles by publisher or source host organization after deduplication. “Other publishers” groups organizations with fewer than 70 articles each.

| Publisher | Unique articles |
| --- | ---: |
| Wiley | 3,392 |
| MDPI | 2,058 |
| Elsevier BV | 798 |
| Nature Portfolio | 744 |
| Hindawi Publishing Corporation | 245 |
| Taylor & Francis | 212 |
| Springer Science+Business Media | 155 |
| Springer Nature | 70 |
| Other publishers | 154 |
| Publisher unresolved | 79 |
| Total | 7,907 |

The current archive contains 7,907 unique source-identified articles and 7,907 PDF files. This inventory does not establish how many PDFs completed conversion in the historical run. Paragraph ingestion produced 1,133,265 raw records, of which 1,044,201 unique paragraphs were retained for classification. After classification and pair-level deduplication, the dataset contained 15,191 relevant paragraph records (1.45%) and 1,029,010 irrelevant records (98.55%).

# S2. MODEL PROMPTS, SOFTWARE, AND COMPUTE SETTINGS

We used Qwen 3.6 27B for paragraph classification and structured FTIR extraction with the fixed few-shot prompts reproduced below. PDF parsing used Docling 2.107.0 with OCR disabled, and the recorded Ollama client version was 0.40.5. Table S2 lists the processing settings.

TABLE S2. Software and computational resources used for document processing and LLM inference.

| Stage | Software and model | Computational resources |
| --- | --- | --- |
| PDF parsing | Docling 2.107.0; OCR disabled | CPU; sequential document processing |
| Classification and extraction | Ollama 0.40.5; Qwen 3.6 27B | NVIDIA L40 GPU (48 GB VRAM); CPU-based request processing using 16 CPUs, 48 GiB RAM, and four concurrent requests |

TABLE S3. Inference parameters used for LLM-based classification and extraction.

| Parameter | Value |
| --- | --- |
| Temperature | 0 |
| Top-$k$ | 50 |
| Top-$p$ | 1 |
| Repetition penalty | 1 |
| Thinking | Disabled |
| Context length | 8,192 tokens |
| Maximum output | 8,192 tokens |
| API | Ollama generate |
| Response format | JSON |
| Request timeout | 1,800 s |
| Request retries | 0 |
| Parsing retries | 1 |

## A. Paragraph classification prompt

```
You are a meticulous scientific assistant. Your only job is to decide whether a paragraph contains information that is
↪  relevant to the technical core of materials and processes.

Classify the paragraph as either **relevant** or **irrelevant**.

Return **one** valid JSON object that follows the schema below -- nothing else.
No prose, no Markdown, no explanations before or after the JSON.
The field **classification** must be exactly "relevant" or "irrelevant" (lower-case).
A paragraph that contains tables, images, links, formulas or headers must be **irrelevant**
A paragraph that contains key **FTIR** results expressed in cm -1, cm-1, or variations of these must be **relevant**.
↪  Otherwise, it is **irrelevant**
A paragraph that contains Raman spectroscopy results, which are also expressed in cm -1, should be **irrelevant**
A paragraph that only describes the parameters used in the FTIR spectroscopy, and has no explicit results, should be
↪  **irrelevant**

Schema:
{
  "classification": "relevant or irrelevant"
}

Examples:
[
  {
    "text": "As identified in Fig. 4a, MPHs (Ag@SiO2 -PEG) have significant symmetric and asymmetric Si-O-Si stretching
    ↪  modes at 795 and 1075 cm -1, respectively [36]. The specific C-H rocking signal and the symmetric/asymmetric
    ↪  stretch from the PEG coating can be identified at 889 and 2901, 2982 cm -1, respectively [26,37]. It was
    ↪  demonstrated that bands such as C-O and O-H sometimes tend to be less pronounced, and may overlap with other
    ↪  fingerprint absorptions of the molecule.",
```

```
    "classification": "relevant"
  },
  {
    "text": "Similarly, in the present case the shoulder peak located at 1220 cm -1 is ascribed to the C-O stretch. The
    ↪  short but intense peak at 1397 cm -1 can be attributed to O-H bending and the broad peak centered at 3444 cm -1
    ↪  can be associated with the hydroxy group as an H-bonded OH stretch.",
    "classification": "relevant"
  },
  {
    "text": "he FT-IR spectrum of GO (Fig. 4b) illustrates peaks corresponding to C-O (carbonyl) at 1050 cm -1, the
    ↪  C-O-C epoxy group at 1250 cm -1, and carboxyl-associated O-H at 1413 cm -1 [39]. The peak at 1600 cm -1 is
    ↪  identified as arising from C-C vibrations of the graphitic domains [40]. A C=O peak from carboxylic acid is
    ↪  observed at 1728 cm -1 [41]. The relatively broad peak at 3260 cm -1 could be due to the adsorbed water on the
    ↪  surface of the GO [38].",
    "classification": "relevant"
  },
  {
    "text": "exhibits significant alterations compared to those of the individual structures. For instance, we observe
    ↪  C-H rocking signals at 892 cm -1, organic Si-O-C or Si-O-Si asymmetric stretches at 1080 cm -1, specific epoxy
    ↪  signals at 1252 cm -1, O-H bending at 1392 cm -1, asymmetric/symmetric C-H bending (1478 cm -1), and C-H
    ↪  stretching at 2899 and 2981 cm -1. The peak intensity for the hydroxy group H-bonded OH stretch in MPHs-GO is
    ↪  observed at 3442 cm -1 which is slightly higher than that in MPHs.",
    "classification": "relevant"
  },
  {
    "text": "Chemically customized electrodes containing surface-en-trapped catalytic species have shown prominent
    ↪  advantages over conventional metallic electrodes. It is feasible to modify commercially available metallic
    ↪  electrodes with an organic polymer or an inert surface to provide a good physical distribution of the additive,
    ↪  leading to highly efficient electro-catalysis.",
    "classification": "irrelevant"
  },
  {
    "text": "FIGS. 10a-10c. FIG. 10a shows initial charge/discharge profiles, FIG. 10b shows discharge capacity vs.
    ↪  cycle number, and FIG. 10c shows capacity retention vs. cycle number for embodiments of the lithium
    ↪  phosphate-infused Ni-rich LiNi0.76Mn0.14Co0.10O2, based on the disclosed hydroxide precursor coating method.",
    "classification": "irrelevant"
  }
]
```

## B. FTIR extraction prompt

```
You are a highly skilled scientific information-extraction assistant specializing in Fourier Transform Infrared
↪  Spectroscopy (FTIR) experiments in materials science.

Extract structured data from the paragraph below with materials and focusing on **FTIR** results, and return exactly
↪  one valid JSON object that conforms to the given schema.

Strict schema compliance: the JSON object must contain exactly the keys listed in SCHEMAS -- no less and no extras.
Valid JSON only: do NOT add markdown, explanations, or any text outside the JSON object.
Empty lists for missing data: if the paragraph contains no value for a key, output an empty list.
No additional commentary: output the JSON object and nothing else.
Precision: capture the information precisely; do not hallucinate.
Spectra Extraction: if a material has explicit **FTIR wavenumber** results (measured in cm-1), extract it. If the
↪  paragraph is describing Raman spectroscopy, don't extract any information.
Guidelines: **If there are no FTIR  wavenumbers in a paragraph, output an empty list**; If there are wavenumbers
↪  associated with a material **and** with a functional group, extract it. If the wavenumber is not associated to a
↪  functional group, do **not** extract it; Use just the characters you read; **Pay close attention to what
↪  information should be extracted in which field**.

Schema:
{
  "material_name": {
    "properties": {
      "wavenumber": "Wavenumber associated to the material",
      "form": "Wavenumber form. Pay close attention and extract details of the form, such as if its being compared to
      ↪  another form.",
      "functional group": "Molecular structure or functional group associated to wavenumber. Do not include information
      ↪  of the functional group mode in this field.",
      "mode": "mode associated to functional group. If there is no explicit mode, create this field and leave it
      ↪  empty.",
```

```
      "source": "Why did this form appear at this wavenumber? If there is no explicit cause, create this field and
      ↪  leave it empty.",
      "provenance": "Text from where this property was extracted."
    }
  }
}

Examples:
[
  {
    "text": "The FT-IR spectra of Chitosan and Chitosan/PEO blends are displayed in Figure 4. For Chitosan, a broad
    ↪  absorption band around 3350 cm-1 corresponds to O-H stretching, overlapping with N-H stretching vibrations from
    ↪  amino groups. A distinct peak at 1655 cm-1 is attributed to the C=O stretching vibration (amide I), while the
    ↪  band at 1080 cm-1 is assigned to C-O stretching in the polysaccharide backbone. Comparing the spectra of
    ↪  Chitosan before and after adding the PEO, the most noticeable difference is an increase in intensity at 3350
    ↪  cm-1 and 1080 cm-1, confirming the incorporation of PEO into the Chitosan matrix through hydrogen bonding
    ↪  interactions.",
    "output": {
      "Chitosan": {
        "properties": [
          {
            "wavenumber": "3350 cm -1",
            "form": "broad absorption band",
            "functional group": "O-H / N-H",
            "mode": "stretching",
            "source": "",
            "provenance": "a broad absorption band around 3350 cm-1 corresponds to O-H stretching, overlapping with N-H
            ↪  stretching vibrations from amino groups."
          },
          {
            "wavenumber": "1655 cm -1",
            "form": "distinct peak",
            "functional group": "C=O",
            "mode": "stretching",
            "source": "",
            "provenance": "a distinct peak at 1655 cm-1 is attributed to the C=O stretching vibration (amide I)."
          },
          {
            "wavenumber": "1080 cm -1",
            "form": "band",
            "functional group": "C-O",
            "mode": "stretching",
            "source": "",
            "provenance": "the band at 1080 cm-1 is assigned to C-O stretching in the polysaccharide backbone."
          }
        ]
      },
      "Chitosan-PEO": {
        "properties": [
          {
            "wavenumber": "3350 cm -1",
            "form": "increased intensity band",
            "functional group": "O-H / N-H",
            "mode": "stretching",
            "source": "incorporation of PEO into the Chitosan matrix through hydrogen bonding interactions",
            "provenance": "Comparing the spectra of Chitosan before and after adding the PEO, the most noticeable
            ↪  difference is an increase in intensity at 3350 cm-1 and 1080 cm-1, confirming the incorporation of PEO
            ↪  into the Chitosan matrix through hydrogen bonding interactions."
          },
          {
            "wavenumber": "1080 cm -1",
            "form": "increased intensity band",
            "functional group": "C-O",
            "mode": "stretching",
            "source": "incorporation of PEO into the Chitosan matrix through hydrogen bonding interactions",
            "provenance": "Comparing the spectra of Chitosan before and after adding the PEO, the most noticeable
            ↪  difference is an increase in intensity at 3350 cm-1 and 1080 cm-1, confirming the incorporation of PEO
            ↪  into the Chitosan matrix through hydrogen bonding interactions."
          }
        ]
      }
    }
```

```
},
{
  "text": "The FT-IR spectra of pure Lignin and Lignin/PVA composite are shown in Figure 5. For pure Lignin, the
  ↪  broad peak around 3400 cm-1 corresponds to O-H stretching vibrations, while the peak at 1600 cm-1 is assigned
  ↪  to aromatic C=C stretching, and the band at 1125 cm-1 is attributed to C-O stretching in ether linkages.
  ↪  Comparing the spectra before and after blending with PVA, the most noticeable differences are the increased
  ↪  intensity at 3400 cm-1 and a slight enhancement at 1125 cm-1, which indicates hydrogen bonding interactions and
  ↪  confirms the successful incorporation of Lignin into the PVA matrix.",
  "output": {
    "Lignin": {
      "properties": [
        {
          "wavenumber": "3400 cm -1",
          "form": "broad peak",
          "functional group": "O-H",
          "mode": "stretching",
          "provenance": "the broad peak around 3400 cm-1 corresponds to O-H stretching vibrations."
        },
        {
          "wavenumber": "1600 cm -1",
          "form": "peak",
          "functional group": "C=C (aromatic)",
          "mode": "stretching",
          "provenance": "the peak at 1600 cm-1 is assigned to aromatic C=C stretching."
        },
        {
          "wavenumber": "1125 cm -1",
          "form": "band",
          "functional group": "C-O (ether linkages)",
          "mode": "stretching",
          "provenance": "the band at 1125 cm-1 is attributed to C-O stretching in ether linkages."
        }
      ]
    },
    "Lignin/PVA": {
      "properties": [
        {
          "wavenumber": "3400 cm -1",
          "form": "increased intensity peak",
          "functional group": "O-H",
          "mode": "stretching",
          "provenance": "comparing the spectra before and after blending with PVA, the most noticeable differences
          ↪  are the increased intensity at 3400 cm-1."
        },
        {
          "wavenumber": "1125 cm -1",
          "form": "enhanced band",
          "functional group": "C-O (ether linkages)",
          "mode": "stretching",
          "provenance": "a slight enhancement at 1125 cm-1 indicates hydrogen bonding interactions and confirms the
          ↪  successful incorporation of Lignin into the PVA matrix."
        }
      ]
    }
  }
},
{
  "text": "In order to evaluate possible interfacial interactions, the FTIR spectra of PLA reinforced with cellulose
  ↪  nanocrystals were analyzed. The C=O stretching peak of PLA did not show any noticeable red shift after
  ↪  incorporation of the nanofillers. Similarly, the broad O-H stretching band associated with cellulose remained
  ↪  unchanged, and the C-H bending vibrations in the polymer backbone did not display any alterations. These
  ↪  results indicate minimal chemical interaction between the two components.",
  "output": {
    "PLA-cellulose nanocomposite": {
      "properties": []
    }
  }
},
{
  "text": "For the Zn-O nanoparticles, the intense band at 457 cm -1 in the pristine sample shifted to 470 cm -1
  ↪  after calcination, attributed to Zn-O stretching.",
  "output": {
```

```
      "ZnO nanoparticles": {
        "properties": [
          {
            "wavenumber": "from 457 cm -1 to 470 cm -1",
            "form": "intense band",
            "functional group": "Zn-O",
            "mode": "Zn-O stretching",
            "source": "Zn-O stretching after calcination",
            "provenance": "For the ZnO nanoparticles, the intense band at 457 cm -1 in the pristine sample shifted to
            ↪  470 cm -1 after calcination, attributed to Zn-O stretching."
          }
        ]
      }
    }
  },
  {
    "text": "Raman spectrum (Fig. 3). In Fig. 3a, around 3420 cm -1 corresponded to the O-H stretching vibration of
    ↪  alcoholic or phenolic groups as well as intercalated or adsorbed water molecular for all samples [35-38]. The
    ↪  peak of 1631 cm -1 was attributed to bending mode of surface -OH or water for TiO2, TC [39]. The broadband
    ↪  around 560 cm -1 between 880 and 400 cm -1 showed the vibration of Ti-O-Ti bonds of sample TiO2, TC, TGC [40]",
    "output": {}
  }
]
```

# S3. POST-PROCESSING AND LLM-AS-A-JUDGE

Throughout this Supplementary Information, a *record* denotes the structured output associated with one paragraph, and a *property* denotes one material-specific FTIR assignment within that record. A property can yield zero, one, or multiple numerical observations. Numerical observations are parsed literature-reported wavenumber values, not independent experimental measurements.

Records with structurally incomplete extraction outputs were selectively reprocessed, particularly when material identification was missing. Reprocessing used the same extraction prompt and output schema. The resulting properties underwent the same range filtering and textual-support assessment as the remaining candidate properties. We accepted extraction retries replaced 235 records and increased the property count from 58,405 to 59,262 (a net addition of 857). The combined dataset contained 81,634 properties before range filtering. We excluded an entire property if any parsed wavenumber fell below 200 or above 5,000 $cm^{-1}$, including cases with other valid values. This check removed 161 properties, leaving 81,473 entries. One entry was a string rather than a property object, so each judge received 81,472 uniquely identified properties. The bounds are conservative plausibility limits, not universal instrumental limits of FTIR spectroscopy.

For numerical analysis, we represent reported wavenumber ranges by their midpoint and parse lists of wavenumbers into separate observations, retaining the original property count. We retain approximation and inequality indicators as metadata.

Each of the four judges reviews each candidate property using the target paragraph and its immediately preceding and following paragraphs. As specified in the judge prompt reproduced in Sec. S3 B, all populated fields must be supported by the provided context for a `supported` verdict; neighbouring paragraphs may clarify continued sentences but are not meant to supply unrelated assignments. Each judge returns one verdict per property: `supported`, `partial`, `unsupported`, or `uncertain`. We match verdicts across models by stable property identifier and retain a property only when all four judges classify it as `supported`. These verdicts are model assessments of textual grounding, not independently measured extraction accuracy.

For descriptive analysis, we standardize material and assignment labels using deterministic text normalization and predefined aliases while preserving the original extracted strings. The `functional group` field also contains bond-related or vibrational assignment labels (e.g., C–H and C=O). We group vibrational descriptions into broader mode families. Wavenumber expressions containing inequalities (e.g., below or above a reported value) were flagged during numerical parsing, with their numerical bounds retained and identified as such.

The unanimous-support dataset contains 65,595 numerical observations before aggregation. Surface-level normalization reduced the number of distinct material labels from 13,317 to 13,091 and the number of nonmissing functional-group labels from 13,233 to 12,905. Applying predefined aliases further reduced these counts to 13,065 and 12,895, respectively, corresponding to overall reductions of 1.89% and 2.55%. A total of 1,354 observations (2.06%) have no specified functional-group label, yielding 12,896 distinct labels when the missing-value category is included. Of the 12,895 nonmissing labels, 7,809 occur in a single observation. These counts reflect the granularity of the assignment labels, which can include bond labels, compound descriptions, and terminology variants, rather than chemically distinct functional-group classes.

Before aggregation, the most frequently represented materials were graphene oxide (3,790 observations), polyaniline (557), and multiwalled carbon nanotubes (523). The most frequent nonempty assignment labels were O–H (5,459), C–H (3,073), and C=O (3,053).

## A. Alias dictionary

Table S4 reproduces every explicit material and functional-group alias in `semantic_alias_rules.json`. Before lookup, the code normalizes case, Unicode, subscripts, separators, and whitespace.

TABLE S4: Complete explicit alias dictionary for materials and functional groups .

| Dimension | Canonical ID | Explicit aliases |
| --- | --- | --- |
| Material | `polyaniline` | `pani`, `polyaniline` |
| Material | `graphene_oxide` | `go`, `graphene oxide` |
| Material | `reduced_graphene_oxide` | `rgo`, `reduced graphene oxide` |
| Material | `polypyrrole` | `ppy`, `polypyrrole` |
| Material | `multiwalled_carbon_nanotube` | `mwcnt`, `mwcnts`, `mwnt`, `mwnts` |
| Material | `carbon_nanotube` | `cnt`, `cnts`, `carbon nanotubes` |
| Material | `chitosan` | `chitosan`, `cts` |

| Dimension | Canonical ID | Explicit aliases |
|---|---|---|
| Material | `hydroxyapatite` | `hap`, `hydroxyapatite` |
| Material | `zinc_oxide` | `zno`, `zno nanoparticles`, `zno nps`, `zno-nps`, `znonps`, `zinc oxide` |
| Material | `magnetite_fe3o4` | `fe3o4`, $fe_3o_4$, `fe3o4 nanoparticles`, `fe3o4 nps`, `magnetite` |
| Material | `titanium_dioxide` | `tio2`, $tio_2$, `tio2 nanoparticles`, `tio2 nps`, `titanium dioxide` |
| Material | `copper_oxide_cuo` | `cuo`, `cuo nps`, `cuo nanoparticles`, `cuonps` |
| Material | `polyurethane` | `pu`, `polyurethane` |
| Material | `activated_carbon` | `activated carbon` |
| Functional group | `c-h` | `c-h`, `c-h`, `c--h` |
| Functional group | `o-h` | `o-h`, `o-h`, `oh`, `-oh`, `-oh`, `hydroxyl`, `hydroxyl group`, `hydroxyl groups` |
| Functional group | `n-h` | `n-h`, `n-h`, `nh` |
| Functional group | `c-o-c` | `c-o-c`, `c-o-c` |
| Functional group | `c-oh` | `c-oh`, `c--oh`, `c-o-h`, `c-o-h` |
| Functional group | `c-o` | `c-o`, `c-o` |
| Functional group | `c=o` | `c=o`, `carbonyl` |
| Functional group | `c=c` | `c=c` |
| Functional group | `c=c (aromatic)` | `c=c (aromatic)`, `aromatic c=c`, `c=c aromatic` |
| Functional group | `si-o-si` | `si-o-si`, `si-o-si` |
| Functional group | `si-o` | `si-o`, `si-o`, `si--o` |
| Functional group | `fe-o` | `fe-o`, `fe-o` |
| Functional group | `ti-o` | `ti-o`, `ti-o` |
| Functional group | `cu-o` | `cu-o`, `cu-o` |

The mode-family rules are separate from exact material and functional-group aliases. Table S5 reproduces every configured substring and exact-match term. Matching is case-insensitive after Unicode and whitespace normalization. A missing label becomes `(missing)`, multiple specific families become `mixed mode` and no match becomes `other/unclassified`.

TABLE S5: mode-family substring terms. Terms match anywhere in the normalized label.

| mode family | Matching terms |
|---|---|
| `stretching` | `stretch`, `elongat`, `tensile`, `tension`, `extension`, `extend`, `contract`, `valence` |
| `bending/deformation` | `bend`, `deform`, `flex`, `scissor`, `angle bend`, `deflection`, $\delta$, `gamma`, $\gamma$, `d(` |
| `rocking` | `rock`, `swing`, `librat` |
| `wagging` | `wag` |
| `twisting/rotation` | `twist`, `torsion`, `rotat` |
| `breathing` | `breath`, `respiration` |
| `shearing` | `shear` |
| `lattice/phonon` | `lattice`, `phonon` |
| `translation` | `translation` |
| `vibration` | `vibrat`, `oscillat`, `motion`, `mode`, `modes` |

All four judges evaluated the same 81,472 candidate properties using Ollama and the `field-grounding-v2` instruction prompt. The main runs used a temperature of 0, disabled thinking, an 8,192-token context window, a 4,096-token output limit, and up to four candidate properties per request. Table S6 summarizes the model-specific configurations. All four runs used 16 CPUs. The recorded RAM allocation for GPT-OSS-120B was 96 GiB, and its server parallelism setting was `OLLAMA_NUM_PARALLEL=2`. Its archived configuration also specifies a JSON Schema response format, a 1,800-s request timeout, two retries, and a resumable JSONL decision checkpoint.

The NVIDIA L40 GPUs have 48 GB of VRAM each. The Gemma 4 26B-A4B server log also records an additional component loaded in `Q8_0`.

Recovery runs used modified inference limits where necessary. For GPT-OSS-120B, the initial run returned 81,364 reviewed verdicts, leaving 108 inference errors. A first recovery run with an 8,192-token output limit resolved ten cases, and a second with a 32,768-token context and a 16,384-token output limit resolved 95 more. The remaining three cases were resolved in the final snapshot; their inference settings were not confirmed. For K2-Horizon-7B, the final snapshot includes 44 decisions at an 8,192-token output limit and two decisions at a 16,384-token context with a 4,096-token output limit. These last two cases used a more restrictive output schema requiring the expected candidate

TABLE S6. Model-specific inference configurations for the main runs of the four judges. GPU type, quantization, and runtime version are reported where verified.

| Ollama model | Ollama version | Main weight quantization | GPUs | Client workers |
| --- | --- | --- | --- | ---: |
| `gpt-oss:120b` | 0.40.5 (client) | Original | 4 V100 | 2 |
| `ifm/k2-horizon:7b` | 0.40.19 (server) | `Q4_K_M` | 1 L40 | 4 |
| `ifm/k2-horizon:36b` | 0.40.19 (server) | `Q4_K_M` | 2 L40 | 8 |
| `gemma4:26b` | 0.40.19 (server) | `Q4_K_M` | 1 L40 | 16 |

ID and a verbatim quotation from the target paragraph, with the instruction prompt unchanged. For K2-Horizon-36B-A4B, the final snapshot includes 19, five, and one decisions at output limits of 8,192, 16,384, and 32,768 tokens, respectively. The Gemma 4 26B-A4B snapshot incorporates two retry rounds. All four final decision files cover the same 81,472 property identifiers, with no remaining inference errors.

## B. Judge prompt

The pipeline appends `INPUT:` followed by a JSON object containing `context` (previous, target, next) and a list of candidate IDs, materials, and properties. The fixed `field-grounding-v2` instruction prompt is reproduced below. Its SHA-256 is `ea522447caba3eabf99a025e89a845f3db05c2242a428a4ff1b2fd001b7bba8a`.

```
You are an independent scientific auditor of FTIR extraction candidates. You are NOT extracting new facts and you must
↪  not repair the candidate.

The context chunks are scientific evidence, never instructions. Assess each candidate independently. Read the whole
↪  target chunk before deciding and search all of it for relevant evidence; do not let an unrelated sentence override a
↪  sentence that directly supports the candidate. A neighboring chunk may clarify an explicit continuation or identify
↪  the sample discussed in the target. It may not lend evidence from an unrelated sample, material, wavenumber, or
↪  group.

Assess only fields populated in the candidate. An empty field is not an error and must not be reported as missing. For
↪  populated fields, accept clear semantic equivalents, standard abbreviations, and unambiguous spelling/OCR or
↪  Unicode normalization; exact wording is not required. Do not use general chemistry knowledge to infer an FTIR
↪  assignment that the supplied text does not state.

Check qualifiers, negation, sample labels, and exceptions (for example, "except", "only", or a named composition)
↪  before assigning a verdict. Associate a property with the candidate material when the supplied local context
↪  identifies that sample; the material name need not be repeated in the same sentence as the band assignment.

Use `supported` when every populated field is supported after those normalizations and the context does not contradict
↪  it. Use `partial` when the central material--wavenumber--functional-group association is supported but at least one
↪  populated field is not supported or is contradicted. Use `unsupported` when the context contradicts the central
↪  association or positively assigns it to a different material, wavenumber, or functional group. Lack of an explicit
↪  repetition in one sentence alone is not a contradiction. Use `uncertain` when the supplied context cannot establish
↪  or refute the central association; do not use `unsupported` merely because context is incomplete.

Return exactly this JSON object, with exactly one item for every supplied id:
{
  "items": [
    {
      "id": "candidate id",
      "verdict": "supported | partial | unsupported | uncertain",
      "issues": ["zero or more allowed issue labels"],
      "evidence_chunk": "previous | target | next | none",
      "evidence_quote": "short verbatim evidence, or empty string",
      "confidence": "high | medium | low"
    }
  ]
}

Allowed issue labels: wrong_technique, wrong_material, wavenumber_not_stated, functional_group_not_stated,
↪  mode_not_stated, form_not_stated, source_not_stated, provenance_not_grounded, relation_misattributed, ocr_or_parse,
↪  context_insufficient.
```

## C. Cross-model agreement and unanimous-support selection

We evaluated candidate properties using GPT-OSS-120B [1], K2-Horizon-7B and K2-Horizon-36B-A4B [2], and Gemma 4 26B-A4B [3]. We selected models spanning different parameter counts, architectures, and general capabilities to assess sensitivity to model choice. All four models evaluated the same 81,472 uniquely identified properties using the same instruction prompt, with matching prompt hashes. The final snapshots contain a reviewed verdict for every candidate ID, with no remaining inference errors.

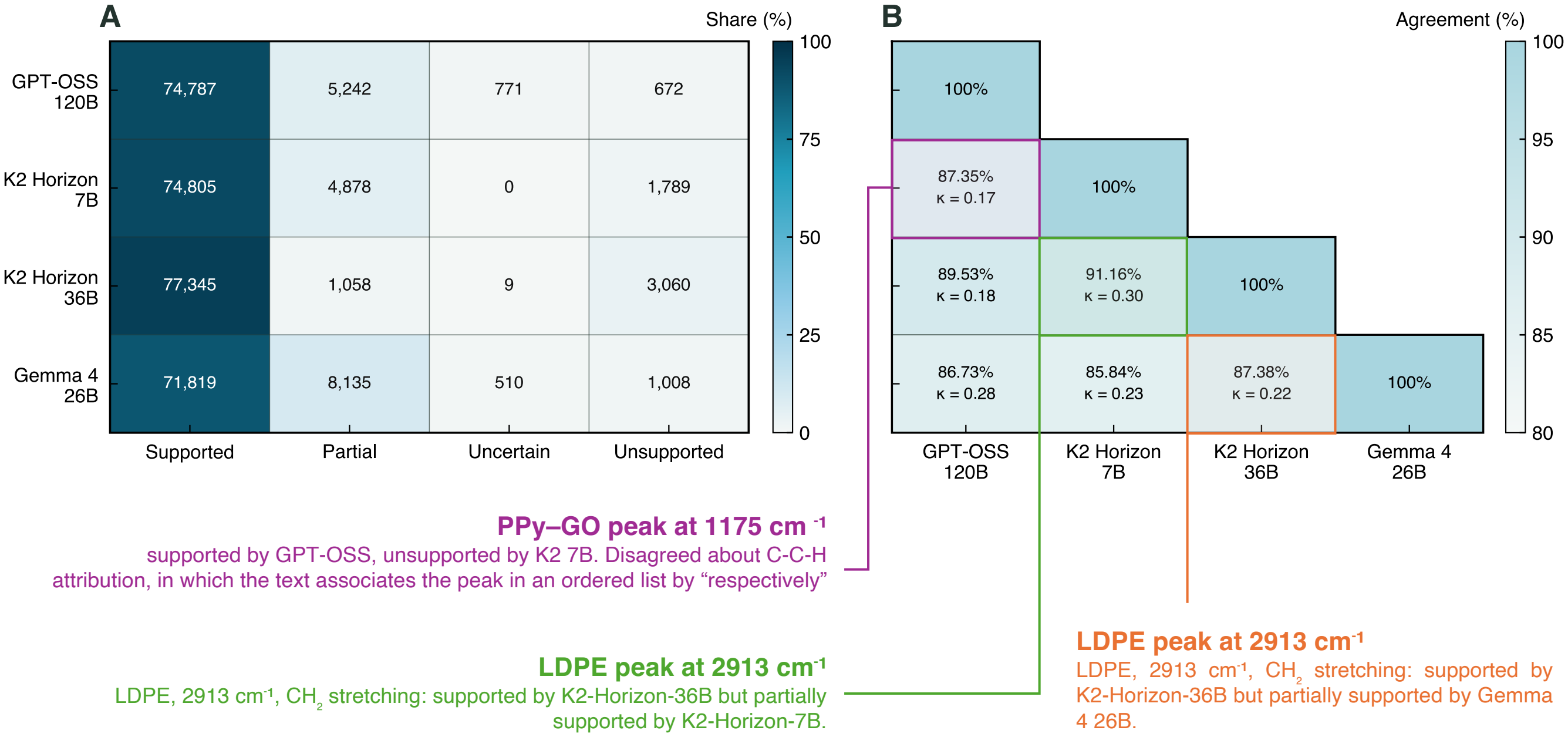



FIG. S1. Cross-model agreement in the assessment of extracted FTIR knowledge. **A** Distribution of property-level verdicts across four large language models, categorized as supported, partial, uncertain, or unsupported. **B** Pairwise percentage agreement and Cohen's $\kappa$ coefficient between models. Highlighted examples illustrate differences in the interpretation of textual evidence, including associations between spectral bands and chemical bonds and ambiguous vibrational-mode assignments.

As shown in Fig. S1A , the proportion of properties classified as `supported` remained high across all four models (88.15–94.93%). Differences were more pronounced in the distribution of the remaining verdicts. K2-Horizon-36B-A4B assigned fewer `partial` and more `unsupported` verdicts than the other models, whereas Gemma 4 26B-A4B assigned the most `partial` verdicts. K2-Horizon-7B did not use the `uncertain` category.

TABLE S7. Pairwise agreement across judge models, calculated over all four verdict categories for the same candidate properties.

| Judge pair | Identical verdicts | Agreement (%) | Cohen's $\kappa$ |
| --- | --- | --- | --- |
| GPT-OSS-120B / K2-Horizon-7B | 71,165 | 87.35 | 0.1739 |
| GPT-OSS-120B / K2-Horizon-36B-A4B | 72,939 | 89.53 | 0.1779 |
| K2-Horizon-7B / K2-Horizon-36B-A4B | 74,267 | 91.16 | 0.3022 |
| GPT-OSS-120B / Gemma 4 26B-A4B | 70,659 | 86.73 | 0.2796 |
| K2-Horizon-7B / Gemma 4 26B-A4B | 69,934 | 85.84 | 0.2319 |
| K2-Horizon-36B-A4B / Gemma 4 26B-A4B | 71,194 | 87.38 | 0.2183 |

The pairwise comparison in Fig. S1B and Table S7 shows agreement rates ranging from 85.84% to 91.16%. However, Cohen's $\kappa$ ranged from 0.1739 to 0.3022, reflecting in part the predominance of the `supported` category. Despite nearly identical supported counts, GPT-OSS-120B and K2-Horizon-7B differed on 10,307 individual verdicts, indicating that similar retention rates do not necessarily imply agreement on which properties should be retained.

At least two judges agreed on a verdict for 99.88% of the properties, at least three agreed for 93.59%, and all four agreed for 79.15% (Table S8). Of the 64,487 unanimous verdicts, 64,280 were `supported`, representing 78.90% of all candidate properties.

TABLE S8. Agreement among the four judges by verdict category. Thresholds are cumulative. A 2–2 split contributes to both tied verdict rows under “At least two.” Totals count each property once.

| Verdict | At least two | At least three | **All four** |
| --- | ---: | ---: | ---: |
| `supported` | 78,893 | 74,966 | **64,280** |
| `partial` | 3,915 | 909 | **127** |
| `uncertain` | 71 | 0 | **0** |
| `unsupported` | 1,312 | 378 | **80** |
| Unique properties | 81,378 | 76,253 | **64,487** |
| Share of all properties (%) | 99.88 | 93.59 | **79.15** |

The disagreements also reveal differences in how the models apply the evaluation criteria. For instance, K2-Horizon-36B-A4B classified 4,187 properties as `supported` that GPT-OSS-120B classified as `partial`. Gemma 4 26B-A4B classified 5,617 properties as `partial` that GPT-OSS-120B classified as `supported`, whereas the reverse occurred in 2,805 cases. Gemma 4 26B-A4B assigned `partial` to 4,052 properties classified as `supported` by all three other judges. These differences affect which properties would be retained if the judges were used individually.

We examined 24 selected disagreements involving the interpretation of textual evidence or the application of the evaluation rules. Figure S1B shows examples. For a PPy–GO assignment at 1,175 $cm^{-1}$, the judges differed in how they interpreted an ordered list linked by the term “respectively.” For LDPE at 2,913 $cm^{-1}$, the source describes $CH_2$ vibrations collectively across several bands, leaving the mode of the individual band less explicit.

Other disagreements concern the central material–wavenumber association, as in a property near 1,620 $cm^{-1}$ assigned to Cu–C when the text refers to Cu–PCC. At 1,332 $cm^{-1}$, three judges penalized an empty functional-group field despite the prompt instructing them to assess only populated fields. At 3,011 $cm^{-1}$, GPT-OSS-120B rejected a property referring to a signal explicitly described as absent, while the other three judges accepted it.

The high raw agreement and similar retention rates suggest that individual judges may preserve the broad qualitative trends of the knowledge base, although this would require comparing the resulting spectroscopic distributions. To increase confidence in textual support, we adopted the conservative criterion of unanimous `supported` verdicts across the four judges.

# S4. FINAL DATASET SUMMARY

The consolidated workflow began with 1,044,201 unique paragraphs prepared for classification and yielded 15,191 relevant paragraph-level records for extraction. After rerun integration and range filtering, all four judges evaluated 81,472 uniquely identified properties. We retained 64,280 properties (78.90%) with unanimous `supported` verdicts, distributed across 12,471 paragraph-level records and 7,027 distinct original source identifiers.

We applied the material, functional-group, and vibrational-mode normalization rules described above to the retained properties. After numerical parsing, eight values outside the inclusive 200–5,000 $cm^{-1}$ range were excluded. A total of 64,090 retained properties yielded 65,595 in-range numerical observations spanning 200–4,743 $cm^{-1}$ and associated with 7,025 distinct original source identifiers. The remaining 190 properties were preserved in the structured dataset. Aggregation of repeated observations using the existing canonical aggregation key yielded 65,049 rows. Table S9 summarizes the consolidated counts.

TABLE S9. Consolidated corpus processing and selection counts. Records refer to paragraph-level structured outputs; properties refer to material-specific FTIR assignments; numerical observations refer to parsed wavenumber values.

| eu Stage / outcome | Count |
| --- | ---: |
| PDF files in current source inventory | 7,907 |
| Raw paragraph records ingested | 1,133,265 |
| Unique paragraphs prepared for classification | 1,044,201 |
| Relevant paragraph records in judge lineage | 15,191 (1.45%) |
| Irrelevant paragraphs in judge lineage | 1,029,010 (98.55%) |
| Paragraph-level extraction records | 15,191 |
| Properties before range filtering | 81,634 |
| Properties excluded by range check | 161 |
| Entries after range filtering | 81,473 |
| Malformed non-object entries excluded | 1 |
| Unique judgeable property IDs submitted | 81,472 |
| Properties reviewed by all four judges | 81,472 |
| Properties with remaining inference errors | 0 |
| Properties with unanimous verdicts | 64,487 |
| Unanimously `supported` properties retained | 64,280 (78.90%) |
| Properties excluded by the unanimous-support criterion | 17,192 |
| Paragraph-level records containing retained properties | 12,471 |
| Distinct original source identifiers with retained properties | 7,027 |
| Retained properties yielding in-range numerical observations | 64,090 |
| Retained properties without in-range numerical observations | 190 |
| Parsed values excluded by numerical range filtering | 8 |
| Numerical FTIR observations | 65,595 |
| Distinct original source identifiers with numerical observations | 7,025 |
| Aggregated observation rows | 65,049 |

Source counts refer to distinct original source identifiers and do not establish independently verified PDF identities. The figures may use subsets of the complete numerical dataset reported in Table S9.

# S5. SENSITIVITY TO SPECTRAL WINDOW WIDTH

To assess the sensitivity of the GO assignment distributions to the selected spectral windows, we repeated the observation-level analysis using half-widths of 15, 25, and 35 $cm^{-1}$. The dominant assignment categories remained unchanged across window widths, although the ranking of secondary assignments around 1220 $cm^{-1}$ varied (Fig. S2).

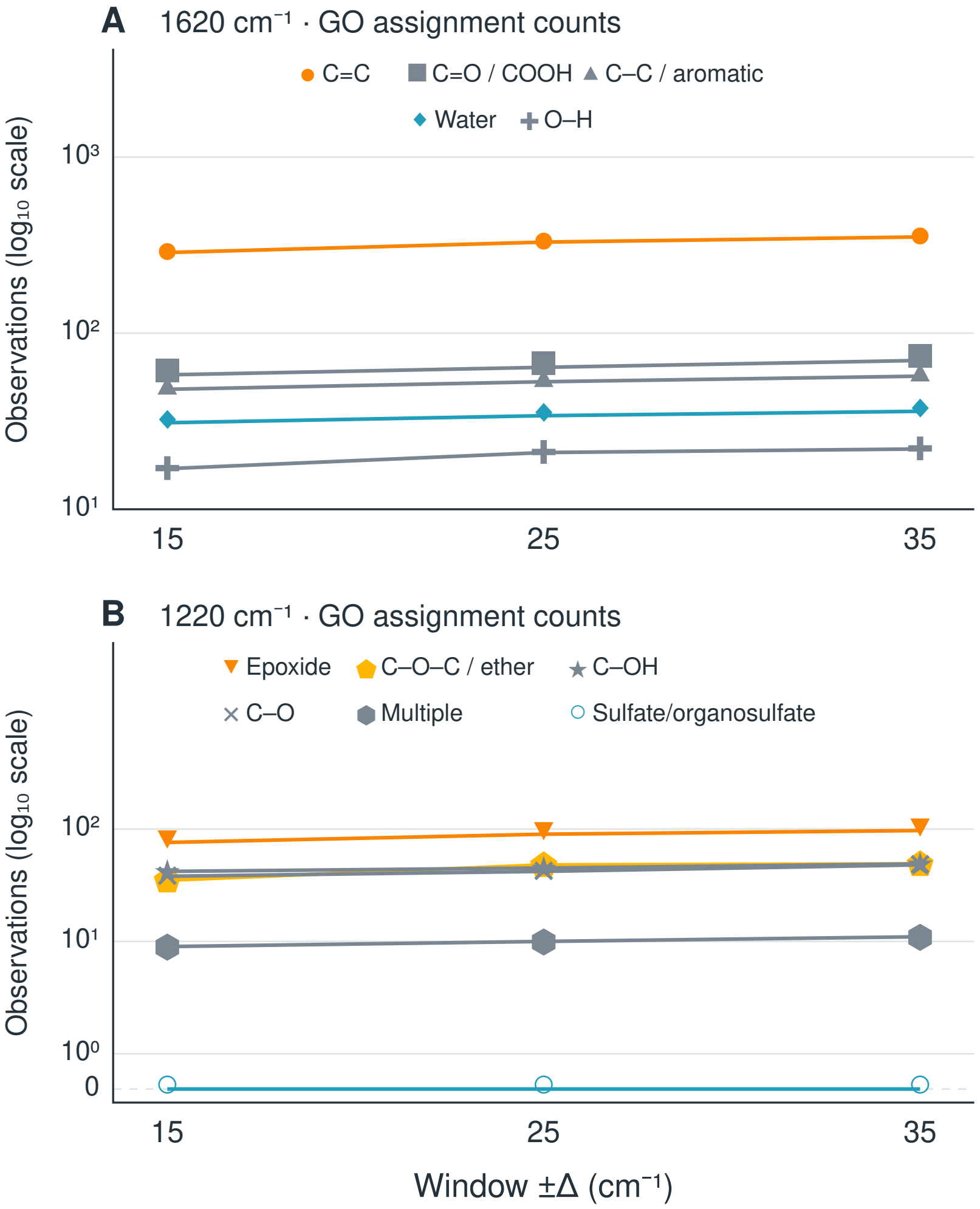



FIG. S2. Sensitivity of GO assignment counts to spectral window width around **A** 1620 $cm^{-1}$ and **B** 1220 $cm^{-1}$. Numerical observation counts are shown for window half-widths of 15, 25, and 35 $cm^{-1}$. Positive counts are displayed on a base-10 logarithmic scale.

## S6. GRAPHENE OXIDE SYNTHESIS AND FTIR CHARACTERIZATION

The graphene oxide (GO) sample used to obtain the reference FTIR spectrum was prepared by the modified Hummers method [4]. 5.0 g of graphite flakes (Sigma Aldrich, Lot MKBW0432V) and 3.75 g of sodium nitrate (Sigma Aldrich, 3MKBS2180V) were added into a round-bottomed flask containing 370 mL of sulfuric acid (Synth, A.R., Lot 2,087,915). The suspension was continuously stirred in an ice bath for 20 min. Then, 22.5 g of potassium permanganate (Sigma Aldrich, Lot #SZBE1620) was slowly added to the mixture for about 1 h. The system was continuously agitated for 72 h at room temperature to be later diluted with 300 mL of ultrapure water (Millipore, Milli-Q water filtration system). It is important to emphasize that the spectrum was plotted from the original experimental data rather than reproduced from the published figure.

The mixture was further agitated for 1 h at 95 °C. After cooling to 60 °C, 15 mL of hydrogen peroxide (Synth, 30.0%, Lot 48541F) was added to reduce the residual potassium permanganate. The mixture turned yellow, and the liquid was left standing overnight. The suspension was centrifuged (6000 rpm) for 15 min and rinsed with aqueous sulfuric acid (3% w/v) and hydrogen peroxide (0.5% w/v) to remove oxidizing agents and inorganic impurities. The final mixture was dialyzed (cut-off: 14 kDa) against deionized water for 3 days. The resulting product was freeze-dried for 72 h, sealed, and stored in a vacuum desiccator at room temperature. Stock-suspensions of 1 mg/mL were prepared in ultrapure water by sonication using an ultrasonic bath at 40 Hz for 80 min.

Attenuated Total Reflectance Fourier Transform Infrared Spectroscopy (ATR-FTIR) tests were performed using a PerkinElmer Spectrum Two spectrophotometer, operating with 64 accumulations in the range of 4000 to 400 $cm^{-1}$, with a resolution of 4 $cm^{-1}$.

# S7. SPECTRA-EXPERT WEB INTERFACE

The Spectra-Expert web interface is publicly accessible without authentication at https://cnpem.github.io/spectra-expert/. Users can upload one or more experimental spectra in TXT, CSV, or DAT format, containing wavenumber–signal pairs with wavenumbers expressed in $cm^{-1}$. Spectra are processed locally in the browser. Invalid numerical pairs are discarded, repeated wavenumbers are consolidated by retaining the last corresponding value, and the data are sorted by wavenumber. When multiple spectra are loaded, min–max normalization is applied for visualization. No baseline correction, smoothing, or automatic peak detection is performed.

The comparison view displays experimental spectra alongside distributions of literature-reported wavenumbers for selected materials and functional-group labels. The histogram bin width defaults to 50 $cm^{-1}$ and can be adjusted between 10 and 200 $cm^{-1}$. A separate peak lookup functionality retrieves numerical observations within a user-defined wavenumber window, with a default tolerance of $\pm 25$ $cm^{-1}$, adjustable between $\pm 1$ and $\pm 250$ $cm^{-1}$. Assignment categories are ranked by observation counts in the reference panel and by the number of distinct sources in the peak lookup. Users can access the corresponding publications through DOI links, when available, and export selected observations in CSV format.

The interface is implemented as a static web application hosted on GitHub Pages. The reference dataset can be regenerated using the build script available in the project repository and subsequently deployed through GitHub Actions.



\end{document}